\RequirePackage{fix-cm}  % scalable CM math in the 7.5-pt SI tables
\documentclass{article}
\usepackage{arxiv}
\usepackage[T1]{fontenc}
\usepackage{url}
\usepackage{graphicx}
\usepackage{amsmath}
\usepackage{amssymb}
\usepackage{booktabs}
\usepackage{array}
\usepackage{longtable}
\usepackage{placeins}
\usepackage{microtype}
\usepackage[font=small,labelfont=bf,labelsep=period]{caption}
\usepackage[round]{natbib}
\usepackage{xcolor}
\usepackage{hyperref}
\hypersetup{colorlinks=true, linkcolor=blue!55!black, citecolor=blue!55!black,
  urlcolor=blue!55!black, pdftitle={Global Design Flood Curves with Uncertainty from a Density Neural Network Trained on Flood Records}, pdfauthor={Chiranjib Chaudhuri}}
\usepackage{orcidlink}
\graphicspath{{figures/}}
\newcommand{\doi}[1]{doi:~\href{https://doi.org/#1}{\nolinkurl{#1}}}

\newtheorem{proposition}{Proposition}

\newcommand{\sdunit}{m$^{3}$\,s$^{-1}$\,km$^{-2}$}
\newcommand{\E}{\operatorname{E}}
\newcommand{\Var}{\operatorname{Var}}
\newcommand{\Cov}{\operatorname{Cov}}
\newcommand{\figfile}[2]{\IfFileExists{figures/#1}{\includegraphics[width=\textwidth]{#1}}{%
\fbox{\parbox[c][7cm][c]{0.9\textwidth}{\centering Figure placeholder: figures/#2\\(see FIGURE\_PLAN.md)}}}}
\newcounter{stext}
\renewcommand{\thestext}{S\arabic{stext}}
\newcommand{\stext}[2]{\refstepcounter{stext}\label{#1}\section*{Text \thestext. #2}}
\newcommand{\run}[1]{\textbf{#1}\enspace}
\newenvironment{proof}[1][Proof]{\par\medskip\noindent\textit{#1.}\enspace\ignorespaces}%
  {\hfill$\square$\par\medskip}

\title{Global Design Flood Curves with Uncertainty from a Density Neural Network Trained on Flood Records}
\renewcommand{\shorttitle}{Global Design Flood Curves with Uncertainty}
\author{Chiranjib Chaudhuri\,\orcidlink{0000-0001-8231-7666}\\
Geosapiens Inc.\\
Qu\'ebec, Canada\\
\texttt{chiranjibchaudhuri@gmail.com}\\
ORCID: \href{https://orcid.org/0000-0001-8231-7666}{0000-0001-8231-7666}}
\date{1 December 2026}

\begin{document}

\maketitle

\begin{abstract}
Flood design at ungauged rivers is a regional frequency problem: the distribution of annual maxima
must be predicted from covariates and short, uneven gauge records. Machine learning
usually regresses quantiles fitted at gauges, inheriting their sampling noise, with no guarantee of
monotone curves or a predictive distribution for a new river. We train a density neural
network on raw records instead. Set-Transformer attention pooling summarizes 85 simulated
annual maxima as a set; with 271 catchment descriptors, density heads give the mean, log-scale and
skew of a log-Pearson type III distribution and a spread head the between-river spread; a deep
ensemble is averaged with boosted trees. Training maximizes a random-effects marginal likelihood
that integrates out each river's offset, enabling training on 1.11 million annual maxima at 27,383
gauges. For any learner so trained, the likelihood reduces to generalized least squares in
the Gaussian linear case, the offset variance must be estimated out of fold, the normal update is
the best linear unbiased predictor, and the lifetime-risk design flood is bounded above by the
predictive curve. At 17,242 gauges with 30 or more years, held out by basin, landscape or climate, with a dissimilarity-dependent
spread, the predictive 100-year flood was exceeded in 0.54 to 0.82\% of years
(nominal 1\%), and its quantile score on observed floods was 33 to 41\% lower than that of
regression of at-site quantiles; the flood for a 10\% risk in 50 years was exceeded at 6.5 to
10.7\% of rivers (8.6 to 9.6\% after five local years). Curves cover 6.67 million reaches.
\end{abstract}


\section{Introduction}
\label{sec:intro}

Bridges, culverts and levees are designed for a flood of chosen rarity, or for a chosen risk of a
larger flood during the design life \citep{yen1970risks,salas2013quantifying}. At a gauge, this
flood comes from a distribution fitted to the annual maxima, in the United States a log-Pearson
type III (LP3) distribution \citep{england2018bulletin17c}. Most rivers have no gauge, and regional
frequency analysis transfers information to them from gauged rivers with similar catchments:
generalized least squares (GLS) regression of flood quantiles
\citep{stedinger1985regional,haddad2011gls}, index-flood methods
\citep{dalrymple1960flood,hosking1997regional} and Bayesian hierarchical models
\citep{renard2011bayesian,lima2016hierarchical}. Global hydrological models such as GEOGLOWS
\citep{hales2025secondgen} now simulate daily flow on almost every river, which adds a covariate
everywhere, although their flood magnitudes can differ strongly from observed ones
\citep{hales2025geoglows}.

In statistical terms the task is conditional density estimation for clustered data. Each river
$s$ is a cluster with covariates $\mathbf{x}_s$ and $n_s$ annual maxima, from 10 to more than 100
years; the years of one river share its departure from any regional curve, so they are not
independent; and the targets are tail quantiles, and a predictive distribution, at a river not in
the data. Two routes are common. The two-stage route fits a distribution at each gauge and
regresses its quantiles or parameters on covariates, lately with machine learning
\citep{desai2021random,zhao2021design}. GLS accounts for the sampling error of the at-site fits in
the linear Gaussian case \citep{stedinger1985regional}, but flexible learners fitted to at-site
quantiles learn that sampling noise \citep{fischer2022stochastic}, can return a 100-year flood below
the 50-year flood \citep{cannon2018mcqrnn,chernozhukov2010rearrangement}, and say little about how
far a new river may depart from the prediction. The one-stage route is distributional regression
\citep{rigby2005gamlss,duan2020ngboost,rugamer2023deepregression}, including density neural
networks whose outputs are the parameters of a distribution
\citep{bishop1994mixture,cannon2010gevcdn,rasp2018postprocessing}. Density networks, as usually
applied, treat observations as independent. For river floods that ignores the shared departure,
and with a bounded LP3 a single year beyond the support of its river's curve has zero likelihood.
Random effects are standard in additive distributional regression \citep{rigby2005gamlss}, and
mixed-effects versions of flexible learners exist \citep{hajjem2014merf,tran2020deepglmm}; we are
not aware of one with a skewed, bounded flood-frequency margin trained on raw records.

RiverLP3 is a nonlinear mixed model whose fixed part is a density neural network. A random offset
shared by all years of a river is integrated out of the likelihood
\citep{pinheiro1995approximations}, so the network is trained on the raw annual maxima and never
sees a fitted at-site curve. The same random-effects view gives the design quantities. The
predictive curve of a new river averages over the offset, the expected-probability flood of
hydrology \citep{beard1960probability}. Because the years of a river are exchangeable but not
independent, the design flood for a lifetime risk is a design life level
\citep{rootzen2013design}, not a return level. A short local record updates the offset by its best
linear unbiased predictor \citep{robinson1991blup,morris1983parametric}. The between-river spread
of a new river must come from out-of-fold residuals: in-sample residuals of a flexible learner are
too small by its optimism \citep{efron2004estimation}, the same reason that the jackknife+ uses
leave-one-out residuals \citep{barber2021jackknife}. Here the spread is parametric and grows with
the river's distance in covariate space from the training gauges \citep{meyer2021aoa}. Calibration
is then checked directly, as the frequency with which held-out annual maxima exceed the predicted
quantiles \citep{gneiting2007calibration}, under cross-validation that holds out whole basins,
landscapes or climates \citep{roberts2017cv}, so that the test rivers differ from the training
rivers as an ungauged river does.

The product is a set of LP3 curves of annual maximum specific discharge (discharge per unit
drainage area, \sdunit) for the 6.67 million reaches of the GEOGLOWS river network, each with a
band for the river's own curve, a predictive curve and the design flood for a chosen lifetime risk,
all of which short local records can update (Fig.~\ref{fig:global}). The contributions are:
\begin{figure}
\centering
\figfile{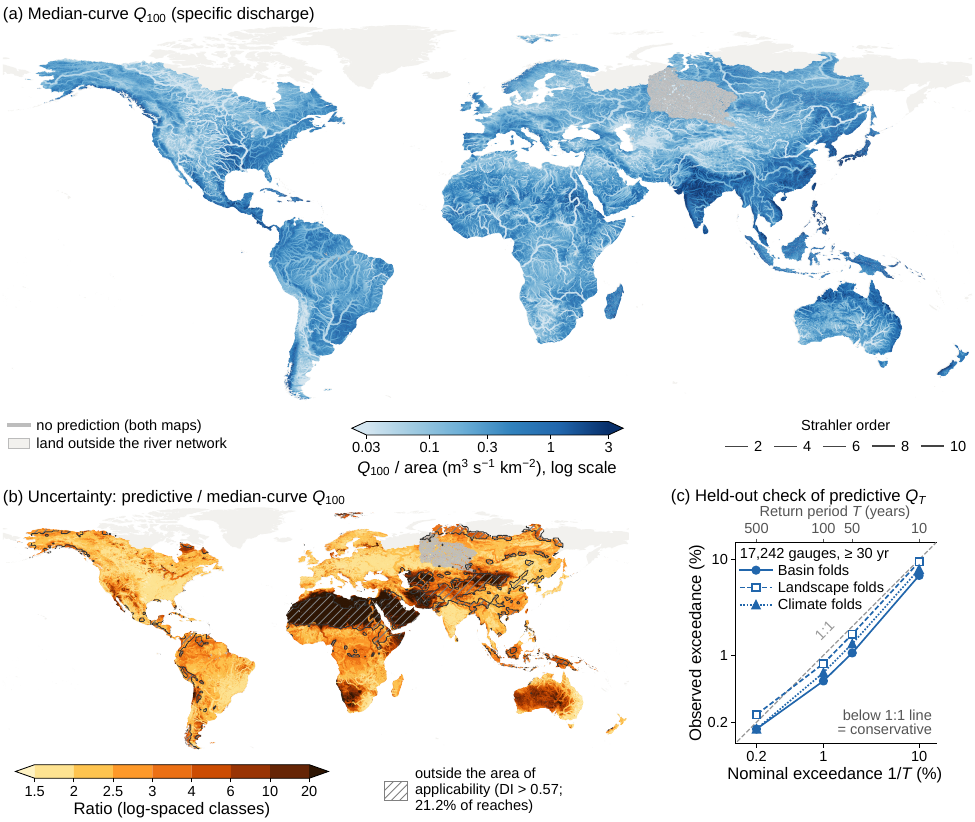}{fig01\_global\_product.pdf}
\caption{The RiverLP3 global product on reaches of Strahler order~$\ge 2$ of the GEOGLOWS river
network. (a) Median-curve 100-year flood $Q_{100}$, specific discharge
(m$^{3}$\,s$^{-1}$\,km$^{-2}$). (b) Predictive over median-curve $Q_{100}$ with the deployed spread
$\tau(\mathbf{x})$; 10.8\% of reaches exceed 20, 95\% of them drier than 250~mm per year. Hatched:
regions mostly outside the area of applicability (dissimilarity index above 0.57). Grey: no
prediction (Ob--Irtysh basin). (c) Held-out share of annual maxima above the predictive $T$-year
flood ($T = 10$ to 500) against the nominal $1/T$, at the 17,242 gauges per protocol with at least
30 years; points below the 1:1 line are conservative.}
\label{fig:global}
\end{figure}
\begin{itemize}
\item[C1.] A density neural network trained on raw flood records through a random-effects
marginal likelihood: Set-Transformer attention pooling over the set of simulated annual maxima
\citep{lee2019settransformer}, density heads for the LP3 parameters, a spread head, and a deep
ensemble \citep{lakshminarayanan2017ensembles} averaged with boosted trees trained on the same
likelihood.
\item[C2.] Properties that hold for any learner trained with this likelihood: its Gaussian linear
limit is GLS, the predictive curve has no upper bound, the offset variance must be estimated out of
fold, the normal update is the best linear unbiased predictor and the LP3 posterior is log-concave,
and the lifetime-risk design flood lies below the predictive curve's flood and, for small risks,
above the median curve's (stated in the Model section, proved in Text~S8).
\item[C3.] An out-of-fold offset spread that grows with a river's dissimilarity to the gauges and,
through the learned spread head, in dry catchments.
\item[C4.] A design flood for a lifetime risk at ungauged rivers and after short local records,
with the regional curve shape treated as uncertain.
\item[C5.] A global design-flood product, tested at 19,434 gauges held out by river basin,
landscape and climate.
\end{itemize}
The next section defines the model, the likelihood, the design quantities and the propositions.
The data and held-out tests, the results and a discussion follow; the Supplementary Information,
appended after the references, holds the proofs and further detail.

\section{The RiverLP3 Model}
\label{sec:model}

\subsection{Flood Frequency Model with a River Offset}
\label{sec:model_def}

Let $Q_{st}$ be the annual maximum of daily mean discharge in year $t$ at river $s$, divided by
the drainage area of its reach. All discharges, quantiles $Q_T$ and their errors in this paper are
such specific discharges (\sdunit); an error in $\log_{10} Q_T$ is the same for discharge, since
area is known at every reach. With $y_{st} = \log_{10} Q_{st}$ and $\mathbf{x}_s$ the descriptors
and simulated flows of the reach, RiverLP3 assumes
\begin{equation}
y_{st} = \mu(\mathbf{x}_s) + b_s + \sigma(\mathbf{x}_s)\,\varepsilon_{st},
\qquad t = 1, \dots, n_s,
\label{eq:model}
\end{equation}
where the $\varepsilon_{st}$ are independent standardized Pearson type III variables with skew
$\kappa(\mathbf{x}_s)$ and $b_s \sim N(0, \tau^2)$ is an offset shared by all years of river $s$.
Given its offset, a river follows an LP3 distribution \citep{england2018bulletin17c} with $T$-year
flood
\begin{equation}
Q_T(b) = 10^{\,\mu + b + \sigma K_T(\kappa)},
\label{eq:qt}
\end{equation}
where $K_T(\kappa)$ is the Pearson type III frequency factor.

The offset is the part of a river's flood level that its descriptors and simulated flows do not
explain: unmeasured catchment traits, human influence (dam regulation, abstraction, urbanization
and other land-use change), errors in records and gauge matching, and model error. We expect
human influence to be the largest, because the descriptors record reservoir cover and buildings
but not dam operation or withdrawals. RiverLP3 does not predict the offset; it integrates it out
in training, carries its spread into the design floods of an ungauged river, and estimates it from
local years where they exist.

\subsection{Density Neural Network}
\label{sec:dnn}

\begin{figure}
\centering
\figfile{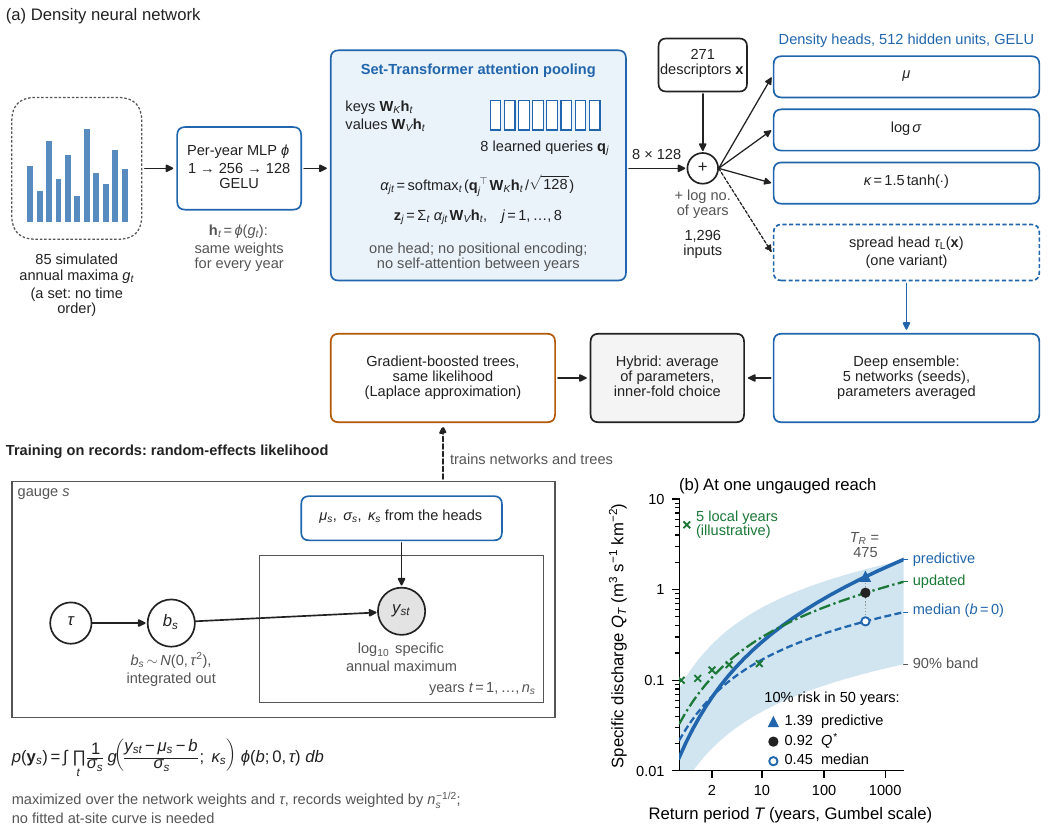}{fig02\_model.pdf}
\caption{The RiverLP3 density neural network and its design quantities. (a) The simulated annual
maxima of a reach, treated as a set, are embedded by a multilayer perceptron and pooled by
Set-Transformer attention with eight learned queries; with the catchment descriptors, separate
density heads output the log-Pearson type III parameters and, in one variant, the spread
$\tau_{\mathrm{L}}$. A five-network ensemble is averaged with boosted trees, and both are trained
on the record likelihood with each gauge's offset $b_s$ integrated out. (b) Design floods of
specific discharge (m$^{3}$\,s$^{-1}$\,km$^{-2}$) at a typical ungauged reach: median curve with
90\% band, predictive curve, curve updated with five local years, and the median-curve,
predictive-curve and risk-targeted ($Q^*$) floods for a 10\% risk in 50 years.}
\label{fig:model}
\end{figure}

The learner $f(\mathbf{x}) = (\mu, \log\sigma, \kappa)$ is a density neural network
\citep{bishop1994mixture} with four parts (Fig.~\ref{fig:model}a).

\emph{Set encoder.} The 85 simulated annual maxima $g_t$ of a reach (1940--2024) are treated as a
set, as in frequency analysis. Each year is embedded by a small multilayer perceptron,
$\mathbf{h}_t = \phi(g_t)$ (one hidden layer of 256 units, width $d = 128$), and the embeddings are
pooled by attention with $m = 8$ learned queries $\mathbf{q}_j$:
\begin{equation}
\mathbf{z}_j = \sum_{t} \alpha_{jt}\, \mathbf{W}_V \mathbf{h}_t, \qquad
\alpha_{jt} = \frac{\exp\!\left(\mathbf{q}_j^{\top} \mathbf{W}_K \mathbf{h}_t / \sqrt{d}\right)}
{\sum_{u} \exp\!\left(\mathbf{q}_j^{\top} \mathbf{W}_K \mathbf{h}_u / \sqrt{d}\right)},
\qquad j = 1, \dots, m.
\label{eq:attention}
\end{equation}
This is the pooling-by-attention block of the Set Transformer \citep{lee2019settransformer},
with the scaled dot-product attention of \citet{vaswani2017attention} applied to per-element
embeddings as in Deep Sets \citep{zaheer2017deepsets}. With no positional encoding and no
self-attention between years, the summary does not depend on the order or number of years; the
eight pooled vectors act as learned summary statistics in place of fixed moments.

\emph{Density heads.} The pooled vectors join the 271 standardized descriptors, and three
separate heads (one hidden layer of 512 units each) output $\mu$, $\log\sigma$ and
$\kappa = 1.5\tanh(\cdot)$. Every return level comes from one distribution, so every curve rises
with return period.

\emph{Spread head.} In one variant a fourth head outputs a river-specific offset spread
$\tau_{\mathrm{L}}(\mathbf{x})$, so the network can say where rivers with the same descriptors
still differ widely, as in dry catchments.

\emph{Ensemble and hybrid.} Five networks trained from different random starts form a deep
ensemble \citep{lakshminarayanan2017ensembles}, averaged by their parameters. Gradient-boosted
trees \citep{chen2016xgboost} trained on the same likelihood are a second learner. Inner folds chose
the average of network and trees in 12 of 15 outer folds and a network alone in three; the global
model is the average (Text~S2).

\subsection{Training on Records: the Random-Effects Likelihood}
\label{sec:estimation}

The likelihood of the record of river $s$ integrates the offset out:
\begin{equation}
p(\mathbf{y}_s) = \int \prod_{t=1}^{n_s} \frac{1}{\sigma_s}\,
g\!\left(\frac{y_{st} - \mu_s - b}{\sigma_s}; \kappa_s\right) \phi(b; 0, \tau)\, db,
\label{eq:joint}
\end{equation}
where $g$ is the standardized Pearson type III density and $\phi$ the Normal density. Training
maximizes $\ell = \sum_s n_s^{-1/2} \log p(\mathbf{y}_s)$ over the network weights and $\tau$ by
stochastic gradient descent, with the integral computed by Gauss--Legendre quadrature (the trees
use its Laplace approximation \citep{tierney1986laplace}); the weights keep long records from
dominating. The offset is what makes the network trainable. Without it, each river's departure
must be absorbed by $\mu$, $\sigma$ and $\kappa$, and one year beyond the upper bound of a
negatively skewed curve has zero likelihood: 32 of 45 inner-fold fits without the offset reached
no finite validation likelihood, and no outer fold produced a model (Text~S2). The network never
sees a fitted at-site curve, so it does not learn the sampling noise of such curves.

\subsection{Design Quantities}
\label{sec:design_quantities}

At an ungauged reach $b$ is unknown and follows $N(0, \tau^2)$ (Fig.~\ref{fig:model}b). The
\emph{median curve} sets $b = 0$; its 90\% band multiplies and divides it by $10^{1.645\tau}$. The
\emph{predictive curve} averages over the offset; its $T$-year flood $\tilde{Q}_T$ solves
\begin{equation}
\int \Pr\!\left[\,y > \log_{10}\tilde{Q}_T \mid \mu + b, \sigma, \kappa\right]
\phi(b; 0, \tau)\, db = 1/T,
\label{eq:predictive}
\end{equation}
an expected-probability flood \citep{beard1960probability,stedinger1983design}. Because all years
of a river share its offset, they are dependent, and the probability of at least one exceedance of
$q$ in a design life of $L$ years is
\begin{equation}
R_L(q) = 1 - \int \left[1 - p_b(q)\right]^{L} \phi(b; 0, \tau)\, db,\qquad
p_b(q) = \Pr\!\left[\,y > \log_{10} q \mid \mu + b, \sigma, \kappa\right].
\label{eq:risk}
\end{equation}
The \emph{risk-targeted design flood} $Q^{*}(R, L)$ solves $R_L(q) = R$, a design life level
\citep{rootzen2013design}. For a known curve, 10\% in 50 years would mean the 475-year flood.

Given $k$ local years with mean $\bar y_k$, the \emph{normal update} estimates the offset as
$w(\bar y_k - \mu)$ with $w = k\tau^2/(k\tau^2 + \sigma^2)$, and the \emph{LP3-likelihood update}
applies Bayes' rule with the LP3 density; the posterior then replaces $\phi$ in
Eqs.~\eqref{eq:predictive} and \eqref{eq:risk}. For lifetime-risk design after updating, the
\emph{shape-aware update} also treats the regional spread and skew as uncertain: the curve's errors
in level, $\ln\sigma$ and $\kappa$ are trivariate Normal with mean and covariance estimated on
inner-fold gauges by simulated moments, and the local years update all three jointly (Text~S6).

\begin{proposition}
\label{prop:all}
For any learner trained with this likelihood (proofs in Text~S8): (a) with $\kappa = 0$ and a
linear mean, the likelihood is the GLS regression of \citet{stedinger1985regional}, with
model-error variance $\tau^2$; (b) the predictive curve has variance $\sigma^2+\tau^2$ and no upper
bound; (c) the out-of-fold moment estimator of the offset variance is unbiased for $\tau^2$ plus
the out-of-fold error of $\hat\mu$, whereas a spread fitted in sample is too small by the learner's
optimism; (d) the normal update is the best linear unbiased predictor of $b$, and the
LP3-likelihood posterior is log-concave for $|\kappa| \le 2$; (e) $Q^{*}$ lies below the
predictive curve's $T_R$-year flood and, for small $R$, above the median curve's.
\end{proposition}

\subsection{An Offset Spread for New Rivers}
\label{sec:spread}

By Proposition~\ref{prop:all}(c), the spread for an unseen river must come from out-of-fold
errors. In each outer fold of the held-out tests, every training gauge is predicted by the
inner-fold model that left it out, and the spread is fitted to the squared departures of the inner
gauges' mean $\log_{10}$ maxima from $\mu$, less the sampling variance. One such value ($\tau =
0.298$) was calibrated in new basins but too small in new landscapes and climates and in dry
catchments, so the deployed spread grows with what the model does not know:
\begin{equation}
\tau(\mathbf{x}) = \max\!\left[\tau_{\mathrm{DI}}(\mathbf{x}),\; c\,\tau_{\mathrm{L}}(\mathbf{x})\right],
\qquad \tau_{\mathrm{DI}}^2 = 0.043 + 0.144\,\min(\mathrm{DI}, 0.77),
\label{eq:tau}
\end{equation}
where DI is the dissimilarity index \citep{meyer2021aoa}, the distance in descriptor space to the
nearest training gauge relative to the mean distance between training gauges, and $c = 1.01$. All
coefficients were fitted on inner-fold departures (Text~S5). On the river network
$\tau_{\mathrm{L}}$ is limited to its range at the training gauges ($\le 1.21$), which changed 11 of
58,302 held-out predictions and no score; reaches drier than the driest training gauge
(37.5~mm per year) are flagged as beyond the gauged climate.
\section{Data and Held-Out Tests}
\label{sec:data}

The GEOGLOWS version~2 river network \citep{hales2025secondgen}, derived from TDX-Hydro
\citep{carlson2024tdxhydro}, has 6,838,900 reaches; 6,670,568 have catchment descriptors (the
Ob--Irtysh basin has none). For each reach we use the 85 annual maxima of daily discharge
(1940--2024) of the retrospective simulation, which routes ERA5 runoff without assimilating
observed flows, and 271 descriptors (Table~S2): area-weighted upstream averages of climate
\citep{karger2017chelsa}, terrain, soils, land cover, glaciers, reservoirs, roads and buildings,
and five attributes of the reach. No descriptor uses observed discharge.

\begin{figure}
\centering
\figfile{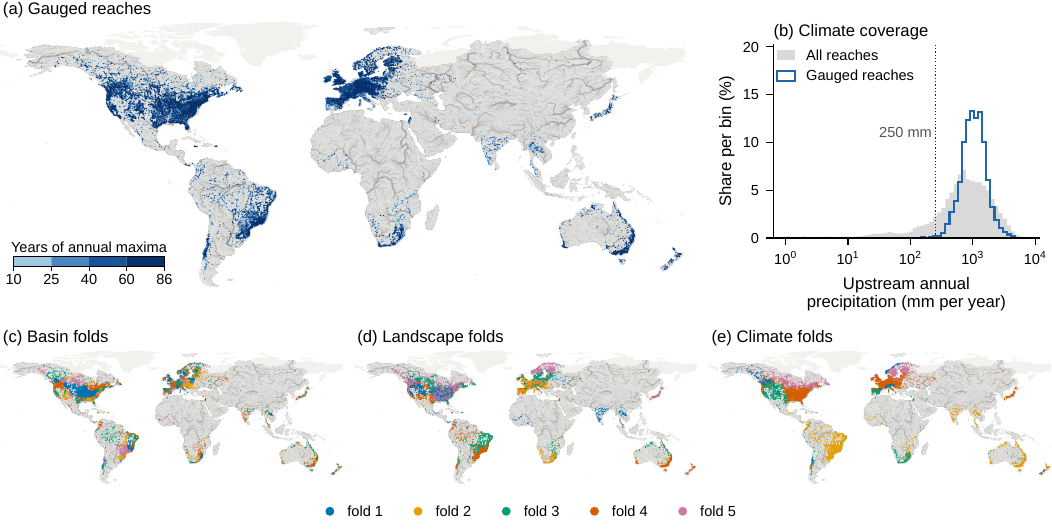}{fig03\_data\_folds.pdf}
\caption{Gauges and held-out protocols. (a) The 27,383 gauged reaches, shaded by record length.
(b) Upstream annual precipitation of all reaches and of gauged reaches (percentage of each set per
bin); dotted line: 250~mm per year. (c)--(e) The five folds of the 19,434 evaluation gauges in the
basin, landscape and climate protocols.}
\label{fig:data}
\end{figure}

Annual maxima of daily mean discharge from 29 archives (Table~S1) were matched to reaches by
drainage area. Gauges with at least 10 positive annual maxima were kept: 27,383 gauges and 1.11
million annual maxima (Fig.~\ref{fig:data}a; median record 38 years). Catchments drier than
250~mm per year are 16\% of reaches but 0.4\% of gauged reaches (Fig.~\ref{fig:data}b).

The 19,434 gauges with at least 25 years are held out in three ways, five folds each
(Fig.~\ref{fig:data}c--e) \citep{roberts2017cv}: \emph{basin} folds hold out whole river systems,
\emph{landscape} folds three to five of 20 regions of similar descriptors, and \emph{climate}
folds one of five climate types. Training gauges within 100~km of a held-out gauge are removed.
Every choice, including the offset spread, is made on three inner folds of the training gauges.
Scores are averaged within the 20 regions and then across them; 95\% intervals come from a basin
cluster bootstrap (Text~S3).

RiverLP3 is compared with 14 established methods (Text~S3): distributions fitted to each reach's
simulation, the official GEOGLOWS return periods, ridge and parameter regression, region of
influence, index flood, random forests and extreme gradient boosting (XGBoost). The strongest,
XGBoost regression of at-site quantiles, is trained on LP3 curves fitted at the training gauges,
the kind of curve it is scored against. Point accuracy is the mean absolute error of
$\log_{10} Q_T$ against at-site LP3 curves (0.1 is a factor of 1.26). As at-site curves are
uncertain (about 0.07 at $Q_{100}$; Text~S4), uncertainty is scored on observed annual maxima:
the share of years above the predictive $Q_T$ (nominally $1/T$), the share of gauges whose at-site
$Q_{100}$ lies in the 90\% band, and the share with at least one of $L$ maxima above the lifetime
design. For updating, the first $k$ annual maxima of each gauge with at least 30 years update its
curve \citep{kuczera1982combining}, which is scored on the full-record curve and on later years.
\section{Results}
\label{sec:results}

\subsection{Global Design Floods}
\label{sec:res_global}

The final model, refitted to all 19,434 evaluation gauges, gives curves for 6,663,960 reaches
(Fig.~\ref{fig:global}). The median-curve $Q_{100}$ ranges from 0.066 to 1.73~\sdunit\ (5th to
95th percentile; median 0.36). The deployed spread has a median of 0.35 (5th to 95th percentile
0.25 to 1.22; 0.25 to 0.65 outside catchments drier than 250~mm per year); the dissimilarity term
sets it on 49.8\% of reaches and the spread head on 50.2\%. The predictive $Q_{100}$ is a median
2.70 times the median-curve $Q_{100}$ (2.52 outside arid catchments). This ratio is the allowance
for not having gauged the river, and it is largest where the model knows least
(Fig.~\ref{fig:global}b): 21.2\% of reaches lie outside the area of applicability (DI above
0.57), and the ratio exceeds 20 on 10.8\% of reaches, 95\% of them drier than 250~mm per year.

In hyper-arid regions the band becomes very wide: below 250~mm per year the median predictive
$Q_{100}$ is about 34 times the median curve, and the top of the 90\% band about 69 times. Here
flood records are nearly absent and the simulation is least reliable, and the product says so,
instead of offering false precision: do not design from the median curve without local data. The
4.1\% of reaches drier than any training gauge are flagged as extrapolation.

\subsection{Calibrated Uncertainty at Held-Out Rivers}
\label{sec:res_calibration}

\begin{figure}
\centering
\figfile{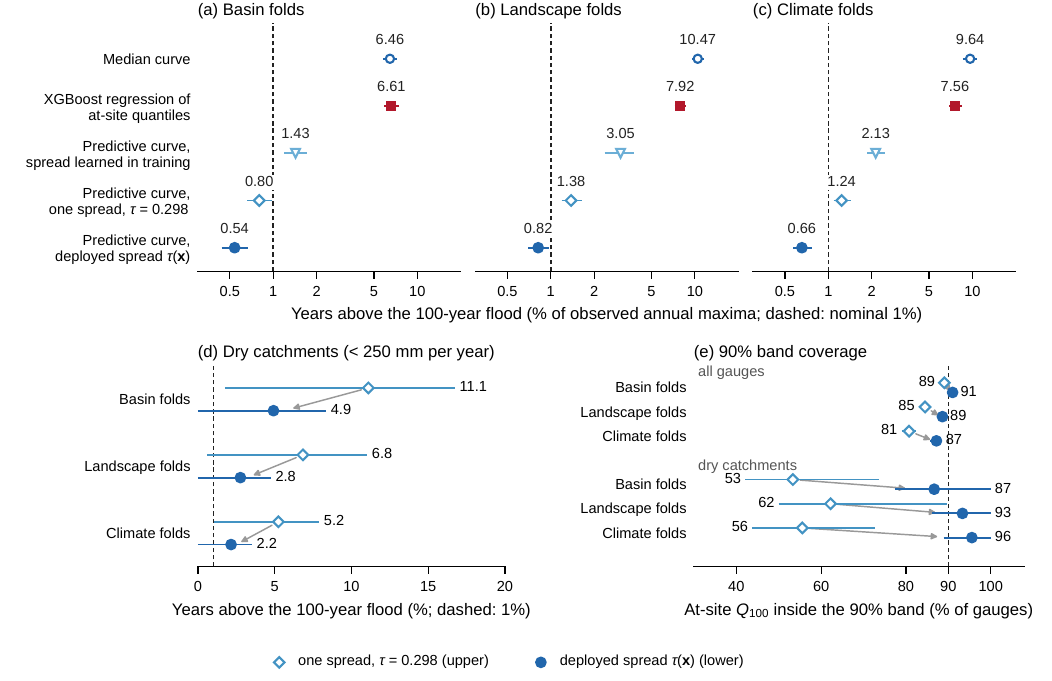}{fig04\_calibration.pdf}
\caption{Calibration at the 17,242 held-out gauges per protocol with at least 30 years (annual
maxima of specific discharge, m$^{3}$\,s$^{-1}$\,km$^{-2}$). (a)--(c) Share of annual maxima above
the 100-year flood of each curve, in basin, landscape and climate folds; dashed: nominal 1\%. (d)
The same in catchments drier than 250~mm per year (45 gauges; gauge means). (e) Share of gauges whose at-site
100-year flood lies in the 90\% band. Arrows: from one spread ($\tau = 0.298$) to the deployed
spread. Bars: 95\% basin cluster bootstrap intervals.}
\label{fig:calibration}
\end{figure}

At the 17,242 held-out gauges per protocol with at least 30 years (Fig.~\ref{fig:calibration}),
estimates of a river's own curve were exceeded too often: the $Q_{100}$ of the median curve was
exceeded in 6.5\% of years on basin folds and 9.6 to 10.5\% on landscape and climate folds, and
that of XGBoost in 6.6 to 7.9\%, against a nominal 1\%. With the spread learned in training, the
predictive $Q_{100}$ was still exceeded in 1.43, 3.05 and 2.13\% of years on basin, landscape and
climate folds, as Proposition~\ref{prop:all}(c) predicts for a flexible learner. One out-of-fold
spread fixed new basins (0.80\%) but not new landscapes and climates (1.38 and 1.24\%) or dry
catchments (5.2 to 11.1\%).

With the deployed spread, the predictive $Q_{100}$ was exceeded in 0.54, 0.82 and 0.66\% of years,
in dry catchments in 2.2 to 4.9\%, and outside the area of applicability in 0.64 to 0.83\%. The
90\% band held the at-site $Q_{100}$ at 91.0, 88.6 and 87.2\% of gauges (87 to 96\% in dry
catchments). $Q_{10}$ was conservative (6.8 to 9.5\% of years) and $Q_{500}$ calibrated (0.17 to
0.24\%, nominal 0.2\%; Fig.~\ref{fig:global}c).

\subsection{Design for a Lifetime Risk}
\label{sec:res_lifetime}

\begin{figure}
\centering
\figfile{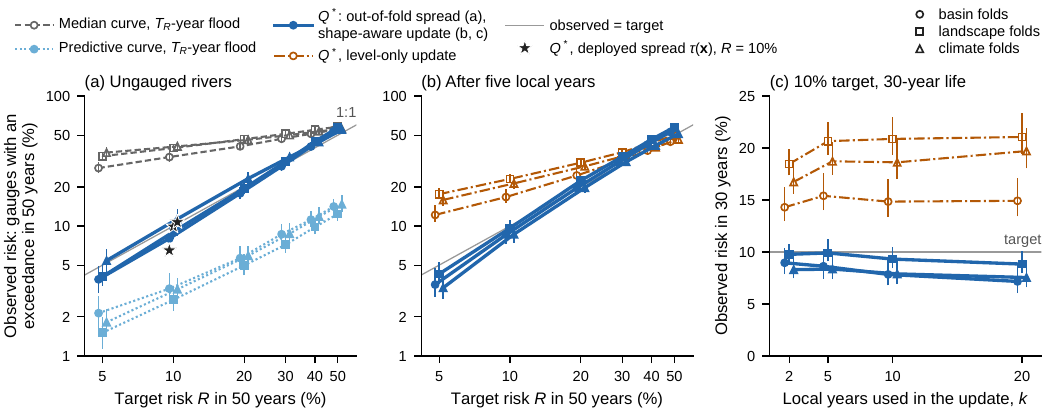}{fig05\_lifetime\_risk.pdf}
\caption{Design for a lifetime risk (floods of specific discharge, m$^{3}$\,s$^{-1}$\,km$^{-2}$).
(a) Ungauged rivers (9,396 held-out gauges per protocol with at least 50 years): share of gauges
with at least one of 50 annual maxima above the design, against the target risk $R$; stars: $Q^*$
with the deployed spread. (b) After five local years, scored on the next 50 (7,008 gauges):
level-only and shape-aware updates. (c) The 10\% design in a 30-year life against the number of
local years $k$. Grey lines: observed equals target. Bars: 95\% basin cluster bootstrap
intervals.}
\label{fig:risk}
\end{figure}

At ungauged rivers, only the risk-targeted flood met its target (Fig.~\ref{fig:risk}a). For a 10\%
risk in 50 years, the median curve's 475-year flood was exceeded at least once in 50 years at 33.9
to 41.0\% of held-out gauges, the predictive curve's at 2.7 to 3.3\%, and the risk-targeted flood
at 6.5, 9.9 and 10.7\%; over targets from 5 to 50\%, the observed risk was 0.78 to 1.16 times the
target (Text~S6). The risk-targeted flood was about twice the median curve's 475-year flood.

After five local years updated the level alone, the 10\% design was exceeded at 16.7 to 23.0\% of
gauges, about twice the target (Fig.~\ref{fig:risk}b). With the shape-aware update it was exceeded
at 8.6\% (7.3 to 10.4), 9.6\% (8.6 to 11.0) and 8.6\% (7.4 to 10.4); with 2 to 20 local years
and a 30-year life, at 7.2 to 9.9\% (Fig.~\ref{fig:risk}c). The design was 1.2 to 1.4 times the
level-only one. The variant was selected on inner-fold gauges before held-out scoring.

\subsection{Updating with Short Local Records}
\label{sec:res_partial}

\begin{figure}
\centering
\figfile{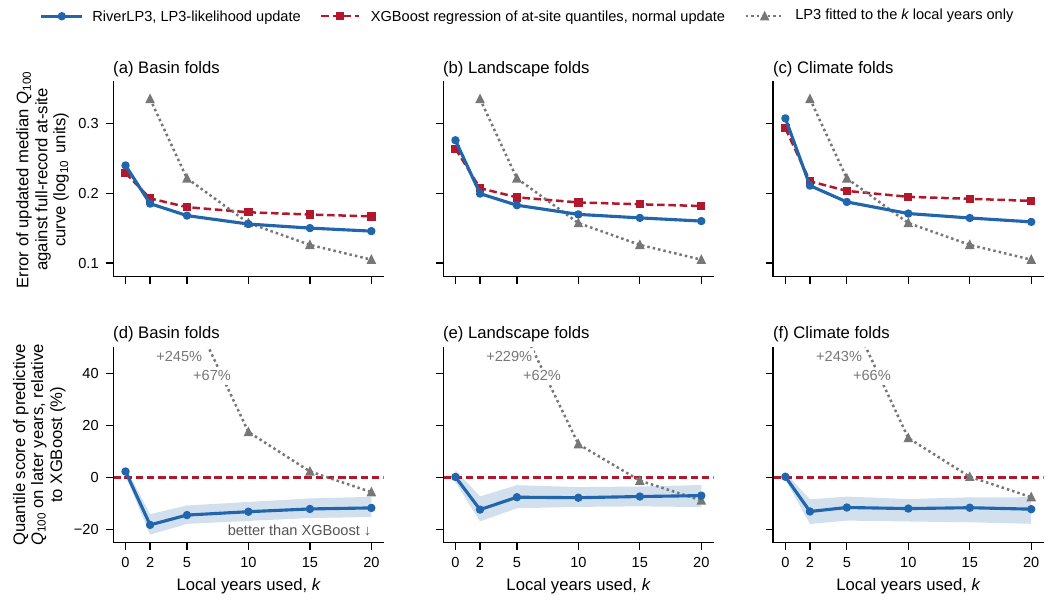}{fig06\_updating.pdf}
\caption{Updating with short local records at the 17,242 held-out gauges per protocol with at least
30 years. (a)--(c) Error of the updated median $\log_{10} Q_{100}$ (specific discharge,
m$^{3}$\,s$^{-1}$\,km$^{-2}$) against the full-record at-site curve, by number of local years, in
basin, landscape and climate folds. (d)--(f) Quantile score of the updated predictive $Q_{100}$ on
later years, relative to XGBoost (dashed). Shading: 95\% basin cluster bootstrap intervals.}
\label{fig:partial}
\end{figure}

A short local record made RiverLP3's curve the best estimate of a river's own curve
(Fig.~\ref{fig:partial}). With five local years, RiverLP3's updated $Q_{100}$ was closer to the
full-record at-site curve than updated XGBoost by 0.012, 0.011 and 0.016 in $\log_{10}$ (with 20
years, 0.021 to 0.030), and its quantile score on later, unseen years was 8 to 15\% lower. An LP3
fitted to five local years alone erred by 0.221, against 0.168 to 0.187 for RiverLP3, and needed
10 to 15 years to match it. The lead comes from the shape of the curve: the two learners erred
alike in level, but RiverLP3 was closer in spread ($\ln\sigma$ error 0.25 against 0.37) and skew
(0.48 against 0.80).

\subsection{What the Network Learned}
\label{sec:res_accuracy}

Under the same likelihood, the network was more accurate than boosted trees (Table~\ref{tab:accuracy};
0.244 against 0.278 at $Q_{100}$ on basin folds), and the deployed average reached 0.244, 0.280
and 0.312, closer than every pooling and linear method. XGBoost regression of at-site quantiles,
trained on the kind of curve it is scored against, stayed closer by 0.011 to 0.014, but 40 to
55\% of its curves decreased somewhere between $Q_2$ and $Q_{500}$, whereas every RiverLP3 curve
was valid and its error in the curve shape $\log_{10}(Q_{10}/Q_2)$ was 11 to 20\% lower.

\begin{table}
\caption{Accuracy at held-out gauges (development cross-validation; see Held-Out Protocols);
region-balanced means, $Q_T$ in specific discharge (m$^{3}$\,s$^{-1}$\,km$^{-2}$). (a) Mean absolute
error of $\log_{10} Q_T$ against log-Pearson type III (LP3) curves fitted to each gauge's full
record (19,434 gauges per protocol); the regression methods, unlike RiverLP3, are trained on such
curves. Bold, underlined: lowest, second lowest among RiverLP3 and the established methods scored on
all five folds. (b) Scores on the observed annual maxima at the 17,242 gauges per protocol with at
least 30 years (as Fig.~\ref{fig:calibration}): quantile score of $\log_{10} Q_T$ ($\times 10^{3}$;
lower is better), share of years above $Q_{100}$ (\%; nominal 1\%) and share of curves
non-decreasing from $Q_2$ to $Q_{500}$ (\%); predictive curve with the deployed spread. Bold: best (for $>\!Q_{100}$,
closest to 1\%). GEV: generalized extreme value; XGBoost: extreme gradient boosting; GEOGLOWS:
Group on Earth Observations Global Water Sustainability.}
\label{tab:accuracy}
\centering
\scriptsize
\setlength{\tabcolsep}{2pt}
\resizebox{\textwidth}{!}{%
\begin{tabular}{lrrrrrrrrrrrr}
\multicolumn{13}{l}{\textbf{(a) Agreement with at-site curves: mean absolute error of $\log_{10} Q_T$}} \\
\toprule
 & \multicolumn{4}{c}{Basin} & \multicolumn{4}{c}{Landscape} & \multicolumn{4}{c}{Climate} \\
\cmidrule(lr){2-5}\cmidrule(lr){6-9}\cmidrule(lr){10-13}
Method & $Q_{2}$ & $Q_{10}$ & $Q_{100}$ & $Q_{500}$ & $Q_{2}$ & $Q_{10}$ & $Q_{100}$ & $Q_{500}$ & $Q_{2}$ & $Q_{10}$ & $Q_{100}$ & $Q_{500}$ \\
\midrule
\multicolumn{13}{l}{\textit{RiverLP3 (this study)}} \\
\quad \textbf{RiverLP3} & 0.216 & \underline{0.216} & \underline{0.244} & \underline{0.276} & 0.258 & \underline{0.257} & \underline{0.280} & \underline{0.310} & \underline{0.265} & \underline{0.278} & \underline{0.312} & 0.345 \\
\addlinespace[2pt]
\multicolumn{13}{l}{\textit{RiverLP3 components}} \\
\quad Density neural network + trees average & 0.215 & 0.216 & 0.243 & 0.274 & 0.256 & 0.257 & 0.283 & 0.314 & 0.265 & 0.278 & 0.312 & 0.345 \\
\quad Density neural network only & 0.213 & 0.214 & 0.244 & 0.276 & 0.265 & 0.264 & 0.286 & 0.314 & 0.275 & 0.284 & 0.317 & 0.350 \\
\quad Density neural network, varying spread & 0.214 & 0.215 & 0.244 & 0.276 & 0.258 & 0.255 & 0.279 & 0.309 & 0.281 & 0.290 & 0.321 & 0.353 \\
\quad Boosted trees only, same likelihood & 0.248 & 0.250 & 0.278 & 0.309 & 0.298 & 0.304 & 0.336 & 0.370 & 0.310 & 0.324 & 0.365 & 0.403 \\
\addlinespace[2pt]
\multicolumn{13}{l}{\textit{Simulation only}} \\
\quad Official GEOGLOWS$^{a}$ & 0.321 & -- & 0.322 & -- & 0.321 & -- & 0.322 & -- & 0.321 & -- & 0.322 & -- \\
\quad Gumbel & 0.321 & 0.300 & 0.322 & 0.350 & 0.321 & 0.300 & 0.322 & 0.350 & 0.321 & 0.300 & 0.322 & 0.350 \\
\quad GEV & 0.325 & 0.306 & 0.315 & 0.343 & 0.325 & 0.306 & 0.315 & 0.343 & 0.325 & 0.306 & 0.315 & \underline{0.343} \\
\quad LP3 & 0.326 & 0.305 & 0.318 & 0.350 & 0.326 & 0.305 & 0.318 & 0.350 & 0.326 & 0.305 & 0.318 & 0.350 \\
\addlinespace[2pt]
\multicolumn{13}{l}{\textit{Simple likelihood models}} \\
\quad Global offset & 0.321 & 0.304 & 0.323 & 0.352 & 0.346 & 0.321 & 0.335 & 0.362 & 0.368 & 0.345 & 0.358 & 0.385 \\
\quad Linear predictor & 0.242 & 0.237 & 0.264 & 0.295 & 0.289 & 0.277 & 0.296 & 0.326 & 0.312 & 0.326 & 0.375 & 0.417 \\
\quad Additive predictor & 0.237 & 0.234 & 0.260 & 0.292 & 0.294 & 0.285 & 0.298 & 0.323 & 0.350 & 0.364 & 0.403 & 0.443 \\
\addlinespace[2pt]
\multicolumn{13}{l}{\textit{Regression of at-site curves}} \\
\quad Ridge, quantiles & 0.235 & 0.234 & 0.257 & 0.285 & 0.285 & 0.284 & 0.307 & 0.333 & 0.327 & 0.334 & 0.358 & 0.386 \\
\quad Weighted ridge, quantiles & 0.239 & 0.243 & 0.286 & 0.325 & 0.277 & 0.283 & 0.326 & 0.366 & 0.334 & 0.340 & 0.377 & 0.412 \\
\quad Spline, quantiles & 0.243 & 0.244 & 0.271 & 0.300 & 0.275 & 0.283 & 0.311 & 0.340 & 0.304 & 0.320 & 0.353 & 0.383 \\
\quad LP3 parameters & 0.235 & 0.235 & 0.259 & 0.287 & 0.285 & 0.285 & 0.308 & 0.334 & 0.340 & 0.342 & 0.366 & 0.395 \\
\quad GEV parameters & 0.236 & 0.237 & 0.260 & 0.293 & 0.283 & 0.283 & 0.302 & 0.331 & 0.332 & 0.336 & 0.371 & 0.416 \\
\addlinespace[2pt]
\multicolumn{13}{l}{\textit{Pooling}} \\
\quad Region of influence & 0.235 & 0.233 & 0.260 & 0.292 & 0.290 & 0.283 & 0.303 & 0.330 & 0.345 & 0.348 & 0.380 & 0.417 \\
\quad \textit{Fixed clusters$^{b}$} & \textit{0.241} & \textit{0.239} & \textit{0.281} & \textit{0.320} & \textit{0.296} & \textit{0.270} & \textit{0.293} & \textit{0.335} & \textit{0.400} & \textit{0.431} & \textit{0.473} & \textit{0.507} \\
\addlinespace[2pt]
\multicolumn{13}{l}{\textit{Trees}} \\
\quad XGBoost, quantiles & \textbf{0.211} & \textbf{0.208} & \textbf{0.234} & \textbf{0.263} & \textbf{0.246} & \textbf{0.249} & \textbf{0.269} & \textbf{0.299} & \textbf{0.264} & \textbf{0.267} & \textbf{0.298} & \textbf{0.326} \\
\quad XGBoost, annual maxima & \underline{0.215} & 0.221 & 0.422 & 0.805 & \underline{0.253} & 0.275 & 0.513 & 0.889 & 0.273 & 0.309 & 0.541 & 0.870 \\
\quad Random forest, quantiles & 0.239 & 0.235 & 0.259 & 0.287 & 0.273 & 0.274 & 0.297 & 0.323 & 0.282 & 0.293 & 0.322 & 0.354 \\
\bottomrule
\end{tabular}}

\smallskip
\resizebox{\textwidth}{!}{%
\begin{tabular}{lrrrrrrrrrrrrrrr}
\multicolumn{16}{l}{\textbf{(b) Held-out observed floods: quantile score ($\times 10^{3}$), exceedance and valid curves}} \\
\toprule
 & \multicolumn{5}{c}{Basin} & \multicolumn{5}{c}{Landscape} & \multicolumn{5}{c}{Climate} \\
\cmidrule(lr){2-6}\cmidrule(lr){7-11}\cmidrule(lr){12-16}
Method & $Q_{10}$ & $Q_{100}$ & $Q_{500}$ & $>\!Q_{100}$ & Valid & $Q_{10}$ & $Q_{100}$ & $Q_{500}$ & $>\!Q_{100}$ & Valid & $Q_{10}$ & $Q_{100}$ & $Q_{500}$ & $>\!Q_{100}$ & Valid \\
\midrule
\quad RiverLP3, predictive & \textbf{65.6} & \textbf{10.9} & \textbf{3.00} & 0.54 & \textbf{100} & \textbf{71.5} & \textbf{11.5} & \textbf{3.23} & 0.82 & \textbf{100} & 72.9 & \textbf{11.6} & \textbf{3.02} & 0.66 & \textbf{100} \\
\quad RiverLP3, median & 71.8 & 16.7 & 7.33 & 6.46 & \textbf{100} & 86.5 & 25.0 & 12.7 & 10.47 & \textbf{100} & 83.9 & 23.0 & 11.5 & 9.64 & \textbf{100} \\
\quad XGBoost, quantiles & 71.2 & 16.3 & 6.44 & 6.61 & 51 & 79.6 & 19.5 & 8.97 & 7.92 & 45 & 78.7 & 18.8 & 7.99 & 7.56 & 60 \\
\quad XGBoost, annual maxima & 65.7 & 11.5 & 3.37 & \textbf{1.22} & \textbf{100} & 72.0 & 12.1 & 3.41 & \textbf{0.96} & \textbf{100} & \textbf{72.3} & 12.1 & 3.40 & \textbf{0.80} & \textbf{100} \\
\bottomrule
\end{tabular}}
\par\smallskip\raggedright\footnotesize
$^{a}$Scored at $Q_2$ and $Q_{100}$ only; nearly coincides with the Gumbel fit to the simulation.\\
$^{b}$No configuration gave finite inner-fold predictions in 3 of 5 basin, 1 of 5 landscape and 3 of 5 climate folds (8 of 25 fold runs over all five protocols); scored on the other folds only (italic), so not comparable.
\end{table}

On the observed annual maxima of held-out rivers the ranking changed (Table~\ref{tab:accuracy}b;
17,242 gauges per protocol with at least 30 years). There the quantile score, the mean pinball loss
of $\log_{10} Q_T$ over a gauge's years and a proper scoring rule for a quantile
\citep{gneiting2007scoring}, was 33\% (95\% interval 29 to 38), 41\% (37 to 46) and 38\% (34 to
43) lower at $Q_{100}$ for RiverLP3's predictive curve than for XGBoost regression of at-site
quantiles in basin, landscape and climate folds, and 53 to 64\% lower at $Q_{500}$. XGBoost quantile
regression of annual maxima, trained on this score, matched the predictive curve at $Q_{10}$
(differences $-0.8$ to $0.8$\%, intervals including zero), and the predictive curve scored 4.5 to
4.9\% lower at $Q_{100}$ and 5 to 11\% lower at $Q_{500}$ (on landscape folds $-13$ to 4\%). Both
were calibrated: their $Q_{100}$ was exceeded in 0.54 to 0.82\% and 0.80 to 1.22\% of years,
against 6.5 to 10.5\% for the median curve and 6.6 to 7.9\% for regression of at-site quantiles.

The ablations (Table~S3) show what the AI components add. Without the offset no model trained.
Attention pooling transferred better than moments of the simulated maxima, which lowered the error
at $Q_{100}$ by 0.016 in new basins but raised it by 0.016 and 0.010 in new landscapes and
climates. Removing the simulated maxima raised the error by 0.019, 0.052 and 0.063. Permutation
importance \citep{fisher2019all} shows that precipitation descriptors set both level and spread,
temperature the spread, and simulated flows and drainage area the level, while no input group
explained more than 6\% of the skew (Text~S7).
\section{Discussion}
\label{sec:discussion}

\subsection{Shape from the Region, Level from the River}
\label{sec:shape_level}

The level of a river's curve transfers poorly: the offset spread is about 0.3 in $\log_{10}$, a
factor of two, and the descriptors leave it unexplained. The shape, the spread and skew that turn
the typical flood into the 100-year flood, transfers better, and RiverLP3 predicted it better than
regression of at-site quantiles. A few local years fix the level but say little about the shape.
The practical rule is to take the shape from the region and the level from local years, the logic
of the index-flood method \citep{dalrymple1960flood} with a learned, river-specific growth curve.

The regional shape is itself uncertain, however: treating it as exact after updating doubled the
failure rate of the lifetime design, and carrying its uncertainty into the update fixed it. Regional
skew deserves particular caution. Bulletin~17C weights the station skew with a regional skew
\citep{england2018bulletin17c,griffis2007evolution}, often regressed on descriptors
\citep{reis2005bayesian}, and skew maps and descriptor-based skews can disagree
\citep{mccuen2001skew}. In RiverLP3 no descriptor group explained more than 6\% of the skew error.
A descriptor-based regional skew should be treated as a prior with stated uncertainty, as the
shape-aware update does, not as a known value.

\subsection{What the Offset Represents}
\label{sec:offset}

The offset collects what makes a river differ from rivers with the same descriptors, and we expect
human influence to dominate it: at the 1,601 evaluation gauges with the most upstream reservoir
cover, the predicted $Q_{100}$ departed systematically from at-site estimates, by 0.04 to 0.08 in
$\log_{10}$ (Text~S1). RiverLP3 handles the offset in three ways. Integrating it out in training
keeps one river's departure from distorting the regional curve, so regulated and natural records
can be used together. At an ungauged river its spread enters the band, the predictive curve and
the lifetime design. With local records it is estimated, so a regulated river's own years correct
its level. For a reach below a large dam, local records are therefore the remedy.

\subsection{Which Design Flood to Use}
\label{sec:which}

The choice depends on the standard. Where a procedure reads a regional best estimate, the median
curve with its 90\% band is the counterpart. Where a return period must allow for uncertainty, the
predictive curve holds on average over unmeasured rivers \citep{beard1960probability}. Where a
lifetime risk is set, neither curve read at $T_R$ is right at an ungauged river, because its years
share one unknown offset \citep{salas2013quantifying}; the risk-targeted flood is. Where the band is
very wide, as in hyper-arid catchments, the regional model alone cannot support a design, and
local records or a site study are needed. These conclusions hold for any regional model with a
between-river variance.

\subsection{Scoring a Design Flood on Observed Floods}
\label{sec:observed}

Agreement with at-site fitted curves favors methods trained on those curves, because they learn
the curves' sampling noise as well as their signal. The proper test of a design flood is the
quantile score on the floods observed at held-out rivers \citep{gneiting2007scoring}. On it,
RiverLP3's predictive curve scored 33 to 41\% lower at $Q_{100}$ than regression of at-site
quantiles in every protocol. Quantile regression of annual maxima, trained on this very score, came
close (4.5 to 4.9\% behind at $Q_{100}$) and was also calibrated and monotone, but it returns
separate quantiles only: no distribution, no band, no update with local years and no design for a
lifetime risk. Of the methods compared, only RiverLP3 combines a calibrated design flood and valid
curves with a full distribution that updates with local years and supports lifetime-risk design.

\subsection{Open Statistical Questions}
\label{sec:open_questions}

Three questions remain open. First, because the spread rule was chosen after a failure was seen
(Limitations), its held-out calibration is an estimate, not a guarantee. A selection step nested
inside the outer folds, or a conformal wrapper on out-of-fold residuals \citep{barber2021jackknife},
would give a guarantee, but only under exchangeability of rivers, which folds held out by landscape
and climate deliberately break. Second, the dissimilarity index is a
heuristic measure of covariate shift; letting the between-river variance grow with distance from
the training gauges inside the likelihood, jointly with the network, is a natural extension.
Third, intervals for a river's own curve after updating are not calibrated, whereas the shape-aware
lifetime design is; carrying the shape uncertainty into the band is a candidate remedy, not yet
tested.

\subsection{Limitations}
\label{sec:limitations}

XGBoost regression of at-site quantiles stayed slightly closer to at-site curves, though not to observed floods. The spread rule was chosen after the
arid failure of one spread was seen (its parameters are fitted on inner folds), and its spread head
comes from a variant not selected as the main learner. In dry catchments the location error
follows that of the GEOGLOWS simulation (correlation 0.89). The curves describe daily mean flows,
so flashy rivers need a peak adjustment \citep{fill2003peak}; the model is stationary
\citep{do2017global}; and intervals after updating are not calibrated. Scores are development
cross-validation.
\section{Conclusions}
\label{sec:conclusions}

This study set out to give engineers a flood frequency curve with stated uncertainty at any river
reach, gauged or not. RiverLP3 provides log-Pearson type III curves of annual maximum specific
discharge for the 6.67 million reaches of the GEOGLOWS network. A density neural network reads the
85 simulated annual maxima of each reach through Set-Transformer attention pooling, together with
271 catchment descriptors, and is trained directly on raw gauge records through a random-effects
likelihood that integrates out each river's offset from its curve. Every reach receives a median
curve, a 90\% band, a predictive curve and the design flood for a chosen lifetime risk, all of
which short local records can update. The product was tested at 19,434 gauges held out by river
basin, landscape and climate. The main conclusions are:
\begin{enumerate}
\item A density neural network can be trained on raw flood records of uneven length if each river's
departure is a random offset integrated out of the likelihood; without the offset, training failed.
Every curve is valid, the curve shape is predicted better than by regression of at-site quantiles,
and on observed floods at held-out rivers the predictive 100-year flood scored 33 to 41\% lower than
that regression.
\item Calibrated uncertainty at ungauged rivers needs an offset spread that grows with dissimilarity
to the gauges and in dry catchments. With it, the predictive 100-year flood was exceeded in 0.54 to
0.82\% of years (nominal 1\%), and the 90\% band held the at-site 100-year flood at 87 to 91\% of
gauges.
\item A lifetime risk cannot be met by reading a return period from a regional curve. The
risk-targeted design flood for a 10\% risk in 50 years was exceeded at 6.5 to 10.7\% of held-out
rivers, and at 8.6 to 9.6\% after updating with five local years.
\item Curve shape transfers between rivers better than level. Engineers can take the spread and
skew from the region and the level from local years, and should treat regional skew as uncertain,
as in Bulletin~17C practice.
\item The product shows where it is weak. In the driest catchments the band is wide, and reaches
drier than any training gauge are flagged, which marks where local records are most needed.
\end{enumerate}
For practice, RiverLP3 turns a regional estimate into a design flood whose risk is stated, can be
checked against held-out records, and improves as local years accumulate. The curves describe daily
mean flows, so flashy rivers need a peak allowance, and the model is stationary. Extending it to
instantaneous peaks and to changing climate and land use are the next steps.

\section*{Data and Code Availability}

Some or all data, models, or code generated or used during the study are proprietary or
confidential in nature and may only be provided with restrictions: the code of the method and of
the training pipeline, the trained network weights, the global product of flood frequency curves,
and the full table of catchment descriptors are proprietary to Geosapiens Inc.
Some or all data, models, or code used during the study were provided by a third party: the gauge
records and catchment descriptors come from the sources listed in Tables~S1 and S2, and the
simulated flows from the GEOGLOWS model \citep{hales2025secondgen}.

\section*{Acknowledgments}

The author thanks the agencies and data-set authors who share gauge records, the GEOGLOWS
programme, and the Global Runoff Data Centre (56068 Koblenz, Germany). There was no funding. The
author is employed by Geosapiens Inc., which owns the production model and sells flood maps and
catastrophe models, not flood-frequency estimates; this did not affect the study. Claude Opus 5.5
(Anthropic) was used for language editing and to help write analysis code; the author checked all
results and text and takes full responsibility.

\section*{Supplementary Information}

Texts S1--S8, Figs.~S1--S3 and Tables~S1--S5 follow the references, in the appendix Supplementary Information.

\FloatBarrier
\bibliography{riverlp3_refs}

\clearpage
\FloatBarrier
\appendix
\setcounter{figure}{0}\setcounter{table}{0}\setcounter{equation}{0}\setcounter{proposition}{0}
\renewcommand{\thefigure}{S\arabic{figure}}\renewcommand{\thetable}{S\arabic{table}}\renewcommand{\theequation}{S\arabic{equation}}
\renewcommand{\theHfigure}{S\arabic{figure}}\renewcommand{\theHtable}{S\arabic{table}}\renewcommand{\theHequation}{S\arabic{equation}}\renewcommand{\theHproposition}{S\arabic{proposition}}
\pdfbookmark[1]{Supplementary Information}{supplementary}
\begin{center}{\Large\bfseries Appendix: Supplementary Information}\end{center}

\noindent\textbf{Contents.} Texts S1 to S8, Figures S1 to S3 and Tables S1 to S5. Headings,
equations, figures and tables without an ``S'' are those of the main text. All flood quantities
are specific discharge (\sdunit). Unless stated otherwise, scores are region-balanced mean absolute
errors (MAE) of $\log_{10}$ specific discharge at held-out gauges against at-site log-Pearson type
III (LP3) curves; intervals are 95\% basin cluster bootstrap intervals; three values given together
are for basin, landscape and climate folds; and ``XGBoost'' is extreme gradient boosting regression
of at-site quantiles.

\stext{txt:data}{Data, gauges and descriptors}

\run{River network and simulation.} The GEOGLOWS version~2 network \citep{hales2025secondgen} has
6,838,900 reaches and none in Greenland, Iceland, Antarctica, the Canadian Arctic Archipelago or
northeastern Siberia. Descriptors exist for 6,670,568 reaches (the other 168,332 are mostly in the
Ob--Irtysh basin), and 6,663,960 also have a simulation. The retrospective simulation (revision~3)
routes ERA5 runoff by matrix Muskingum routing and does not assimilate observed streamflow; its
gauge-based bias correction \citep{hales2023bias} is not applied to the distributed data. A test of
leakage found no sign of it: curves fitted to the simulation agreed no better at the 6,964 gauges
with a Global Runoff Data Centre record, the likeliest source of any gauge information, than at the
others ($-0.011$ to $+0.006$; every interval included zero).

\run{Gauge records.} Annual maxima of daily mean discharge were compiled from about 60 archives, of
which 29 contribute after quality control and removal of duplicates (Table~\ref{tab:sources}).
Instantaneous peaks, weekly or monthly means, reconstructions and satellite estimates were
excluded. A year qualified with at least 80\% valid days or, for a seasonal river, with at least
50\% and a flood season at least 95\% complete. The 2,951 annual maxima equal to zero (0.3\%, at 702
gauges) were removed, so the model describes years with flow; for a river that flows in a share
$p_+$ of years, a conditional $T$-year flood has a calendar return period of $T/p_+$.

\begingroup
\makeatletter
\def\LT@makecaption#1#2#3{\LT@mcol\LT@cols c{\hbox to\z@{\hss\parbox[t]\LTcapwidth{%
  \def\@captype{table}\@makecaption{#2}{#3}}\hss}}}
\par\penalty-100\dimen@=440pt\dimen@ii\pagegoal\advance\dimen@ii-\pagetotal
\ifdim\dimen@>\dimen@ii\ifdim\dimen@ii>\z@\vfil\fi\break\fi
\makeatother
\setlength{\LTcapwidth}{\textwidth}
\fontsize{7.5}{8.8}\selectfont
\begin{longtable}{>{\raggedright}p{0.30\textwidth}rrr>{\raggedright\arraybackslash}p{0.30\textwidth}}
\caption{Primary source of the annual maxima at each gauged reach. Where two archives
covered a station, the primary series is listed (``Data and Held-Out Tests'' and Text~\ref{txt:data}). Evaluation gauges have
at least 25 years.}
\label{tab:sources}\\
\toprule
Source & Gauges & Evaluation & Median & Reference \\
 & & gauges & years & \\
\midrule
\endfirsthead
\multicolumn{5}{l}{Table~\thetable\ (continued)}\\
\toprule
Source & Gauges & Evaluation & Median & Reference \\
 & & gauges & years & \\
\midrule
\endhead
\midrule
\multicolumn{5}{r}{\textit{continued on next page}}\\
\endfoot
\midrule
Total & 27,383 & 19,434 & & \\
\bottomrule
\endlastfoot
GRDC & 5,881 & 5,122 & 53 & \citep{grdc2026discharge} \\
HYSETS & 5,375 & 3,251 & 30 & \citep{arsenault2020hysets} \\
EStreams & 3,874 & 2,279 & 29 & \citep{donascimento2024estreams} \\
GSIM & 2,966 & 1,856 & 31 & \citep{do2018gsim} \\
CAMELS-BR & 2,021 & 1,267 & 35 & \citep{chagas2020camelsbr} \\
Caravan & 1,169 & 616 & 26 & \citep{kratzert2023caravan} \\
CAMELS-DE & 1,166 & 1,026 & 48 & \citep{loritz2024camelsde} \\
GRDC (via Caravan) & 1,083 & 897 & 46 & \citep{kratzert2023caravan} \\
Large-sample compilation$^a$ & 763 & 762 & 53 & \citep{brunner2023drought} \\
ROBIN & 491 & 482 & 69 & \citep{turner2025robin} \\
Environment and Climate Change Canada & 449 & 264 & 27 & -- \\
CAMELS-GB & 363 & 356 & 50 & \citep{coxon2020camelsgb} \\
CAMELS-CL & 291 & 182 & 31 & \citep{alvarezgarreton2018camelscl} \\
LamaH-CE & 291 & 266 & 41 & \citep{klingler2021lamah} \\
Qu\'ebec CEHQ & 225 & 146 & 32 & -- \\
Caravan (Denmark) & 178 & 142 & 33 & \citep{kratzert2023caravan} \\
USGS peak file, daily-mean maxima only$^b$ & 165 & 55 & 18 & -- \\
CAMELS-FI & 154 & 115 & 40.5 & \citep{seppa2026camelsfi} \\
NVE HydAPI (Norway) & 138 & 108 & 43.5 & -- \\
CAMELS-CH & 123 & 111 & 40 & \citep{hoge2023camelsch} \\
Caravan (Israel) & 68 & 51 & 33.5 & \citep{kratzert2023caravan} \\
FOCA (Italy) & 51 & 16 & 17 & \citep{claps2024foca} \\
Thailand Royal Irrigation Dept.\ (Univ.\ Tokyo archive) & 29 & 2 & 17 & -- \\
ArcticNET & 23 & 23 & 45 & \citep{lammers2001arcticnet} \\
CAMELS-AUS & 21 & 21 & 50 & \citep{fowler2021camelsaus,fowler2025camelsaus} \\
CAMELS-ES & 17 & 10 & 25 & \citep{jrc2023camelses} \\
Caravan (Switzerland) & 3 & 3 & 34 & \citep{kratzert2023caravan} \\
WMO & 3 & 3 & 34 & -- \\
CAMELS (US) & 2 & 2 & 39.5 & \citep{addor2017camels} \\
\end{longtable}
\noindent\raggedright\fontsize{7.5}{9}\selectfont $^a$ Compiled by \citet{brunner2023drought} from \citet{dudley2018peak}, CABra \citep{almagro2021cabra}, LamaH, CAMELS-GB, -AUS and -CL.\par
$^b$ Only records the USGS qualifies as maximum daily mean (MAXDAILYMEAN); instantaneous peaks excluded.
\par
\endgroup

\run{Matching and descriptors.} Each station was matched to a reach within 1~km of its reported
location whose contributing area $A_r$ agreed with the reported area $A_g$,
$|A_g - A_r| \le \max(0.15A_r, 0.60a_r)$, with $a_r$ the local catchment area; the closest area and
then the nearest reach were chosen. Where several stations matched one reach (4,330 reaches), one
primary series was chosen and extended only by an archive that agreed with it. The 271 descriptors
(Table~\ref{tab:descriptors}) are 266 layers resampled to 1~km and averaged over the upstream area
of each reach, and five attributes of the reach; they are log-transformed where skewed and
standardized.

\begingroup
\makeatletter
\def\LT@makecaption#1#2#3{\LT@mcol\LT@cols c{\hbox to\z@{\hss\parbox[t]\LTcapwidth{%
  \def\@captype{table}\@makecaption{#2}{#3}}\hss}}}
\par\penalty-100\dimen@=220pt\dimen@ii\pagegoal\advance\dimen@ii-\pagetotal
\ifdim\dimen@>\dimen@ii\ifdim\dimen@ii>\z@\vfil\fi\break\fi
\makeatother
\setlength{\LTcapwidth}{\textwidth}
\fontsize{7}{8.5}\selectfont
\setlength{\tabcolsep}{3pt}
\begin{longtable}{>{\raggedright}p{0.22\textwidth}>{\raggedright}p{0.385\textwidth}r>{\raggedright}p{0.085\textwidth}>{\raggedright\arraybackslash}p{0.22\textwidth}}
\caption{The 271 catchment descriptors. Every raster layer is resampled to the 1~km grid and
averaged over the full upstream area of each reach, weighting grid cells by their area; the
column names of these averaged layers in \texttt{descriptors.parquet} of the data deposit are
\texttt{upstream\_\_<layer>\_mean}. The five attributes of the reach itself in the last group
(river network) are not averaged. $n$ is the number of descriptors in each row.}
\label{tab:descriptors}\\
\toprule
Layer(s) & Description & $n$ & Units & Reference \\
\midrule
\endfirsthead
\multicolumn{5}{l}{Table~\thetable\ (continued)}\\
\toprule
Layer(s) & Description & $n$ & Units & Reference \\
\midrule
\endhead
\midrule
\multicolumn{5}{r}{\textit{continued on next page}}\\
\endfoot
\midrule
Total & & 271 & & \\
\bottomrule
\endlastfoot
\multicolumn{5}{l}{\textit{Climate: CHELSA V2.1, 1981--2010}} \\*
bio01--bio19 & Bioclimatic variables: annual and seasonal temperature and precipitation statistics & 19 & $^\circ$C; mm & \citet{karger2017chelsa,brun2022chelsa} \\
pr\_01--12 & Monthly precipitation & 12 & mm month$^{-1}$ & \citet{karger2017chelsa} \\
tas\_01--12 & Monthly mean air temperature & 12 & $^\circ$C & \citet{karger2017chelsa} \\
tasmax\_01--12 & Monthly mean daily maximum temperature & 12 & $^\circ$C & \citet{karger2017chelsa} \\
tasmin\_01--12 & Monthly mean daily minimum temperature & 12 & $^\circ$C & \citet{karger2017chelsa} \\
pet\_01--12 & Monthly potential evapotranspiration (Penman--Monteith) & 12 & mm month$^{-1}$ & \citet{karger2017chelsa,brun2022chelsa} \\
hurs\_01--12 & Monthly near-surface relative humidity & 12 & \% & \citet{karger2017chelsa,brun2022chelsa} \\
vpd\_01--12 & Monthly vapour pressure deficit & 12 & Pa & \citet{karger2017chelsa,brun2022chelsa} \\
clt\_01--12 & Monthly total cloud cover & 12 & \% & \citet{karger2017chelsa,brun2022chelsa} \\
rsds\_01--12 & Monthly surface downwelling shortwave radiation & 12 & W m$^{-2}$ & \citet{karger2017chelsa,brun2022chelsa} \\
sfcWind\_01--12 & Monthly near-surface wind speed & 12 & m s$^{-1}$ & \citet{karger2017chelsa,brun2022chelsa} \\
gdd5, gsl, gsp, gst, fcf, scd, npp, swb & Growing degree days above 5$^\circ$C; growing season length, precipitation and mean temperature; frost change frequency; snow cover days; potential net primary productivity; site water balance & 8 & various & \citet{brun2022chelsa} \\
pr\_minus\_pet\_01--12 & Monthly precipitation minus potential evapotranspiration (derived) & 12 & mm month$^{-1}$ & \citet{karger2017chelsa,brun2022chelsa} \\
\addlinespace
\multicolumn{5}{l}{\textit{Lightning}} \\*
wglc\_density\_01--12 & Monthly lightning stroke density (WGLC climatology) & 12 & strokes km$^{-2}$ d$^{-1}$ & \citet{kaplan2021wglc,kaplan2022wglc} \\
\addlinespace
\multicolumn{5}{l}{\textit{Terrain: WorldClim 2.1 elevation and derivatives}} \\*
dem & Elevation & 1 & m & \citet{fick2017worldclim} \\
metric\_terrain\_slope & Slope & 1 & $^\circ$ & \citet{fick2017worldclim} \\
aspect (sin, cos), eastness, northness & Aspect as circular mean, and its east and north components & 4 & -- & \citet{fick2017worldclim} \\
mean, profile, tangential, total curvature & Surface curvatures & 4 & m$^{-1}$ & \citet{fick2017worldclim} \\
RuggednessIndex, WetnessIndex, Max\-Upslope\-ElevChange, Min\-Downslope\-ElevChange & Terrain ruggedness; topographic wetness index; largest elevation rise upslope and drop downslope & 4 & m; -- & \citet{fick2017worldclim} \\
\addlinespace
\multicolumn{5}{l}{\textit{Soil: GSDE}} \\*
BD, CLAY, GRAV, SAND, SILT\_depth1--8 & Bulk density; clay, gravel, sand and silt content, at eight depths (layer bottoms 4.5, 9.1, 16.6, 28.9, 49.3, 82.9, 138.3 and 229.6 cm) & 40 & g cm$^{-3}$; \% & \citet{shangguan2014gsde} \\
drainage\_\{very\_poor, \ldots, somewhat\_excessive\} & Area share of six soil drainage classes & 6 & \% & \citet{shangguan2014gsde} \\
awc\_class\_\{0, 15, 50, 75, 100, 125, 150\} & Area share of seven classes of available water capacity (mm m$^{-1}$) & 7 & \% & \citet{shangguan2014gsde} \\
texture\_\{coarse, medium, fine\} & Area share of three topsoil texture classes & 3 & \% & \citet{shangguan2014gsde} \\
reference\_depth\_\{10, 30, 100\}cm & Area share of three reference soil depths & 3 & \% & \citet{shangguan2014gsde} \\
\addlinespace
\multicolumn{5}{l}{\textit{Land cover: Copernicus Global Land Cover 100 m, v3.0.1, 2019}} \\*
Bare, BuiltUp, Crops, Grass, MossLichen, PermanentWater, SeasonalWater, Shrub, Snow & Cover fractions of nine land-cover types & 9 & \% & \citet{buchhorn2020landcover} \\
type1--4, type0\_5 & Tree cover by forest type: evergreen needleleaf, evergreen broadleaf, deciduous needleleaf, deciduous broadleaf, mixed and unknown & 5 & \% & \citet{buchhorn2020landcover} \\
\addlinespace
\multicolumn{5}{l}{\textit{Water, ice and human presence}} \\*
Glacier & Glacier cover & 1 & \% & \citet{rgi2023inventory} \\
Reservoir & Reservoir cover & 1 & \% & \citet{lehner2024gdw} \\
grip4\_total\_dens & Road density, all road types & 1 & m km$^{-2}$ & \citet{meijer2018grip} \\
Building\_density, Building\_height & Building footprint density and mean building height (2023) & 2 & \%; m & \citet{glazer2025tempo} \\
\addlinespace
\multicolumn{5}{l}{\textit{Location}} \\*
lat, lon (sin, cos) & Latitude; longitude as sine and cosine of its circular mean & 3 & $^\circ$; -- & -- \\
\addlinespace
\multicolumn{5}{l}{\textit{River network: GEOGLOWS (TDX-Hydro)}} \\*
upstream\_contributing\_\allowbreak area & Upstream drainage area & 1 & km$^2$ & \citet{hales2025geoglows,carlson2024tdxhydro} \\
distance\_from\_outlet, longest\_channel\_path, total\_channel\_length & Distance from the reach to the river-network outlet; longest channel path in the local catchment; total channel length upstream & 3 & m & \citet{hales2025geoglows,carlson2024tdxhydro} \\
river\_slope & Mean channel slope of the reach & 1 & m m$^{-1}$ & \citet{hales2025geoglows,carlson2024tdxhydro} \\
\end{longtable}
\endgroup

\run{Record period and regulation.} Errors showed no dependence on the midpoint of a gauge's record.
The descriptors include reservoir cover but not dam operation. At the 1,601 evaluation gauges with
the most reservoir cover, errors were no larger than elsewhere ($+0.007$, $-0.014$ to $+0.027$ on
basin folds), but the predicted $Q_{100}$ lay on average 0.04 to 0.08 below the at-site estimates.

\stext{txt:model}{Network, training, selection and numerics}

\run{Training.} The density neural network is described in the main text. Descriptors are limited
to 10 standard deviations; heads use dropout 0.1. Training uses AdamW (learning rate
$3\times10^{-4}$, batches of 1,024 gauges, gradient clipping at 1), halves the learning rate when
the validation loss stalls and stops after 40 epochs without improvement. The loss of gauge $s$ is
$-\sqrt{n_s}\,\log p(\mathbf{y}_s)/n_s$ (Equation~4) with the weights normalized to mean 1. In the
Normal limit, a record of 85 years then has 0.55 times the weight on the location of one of 25
years but 1.84 times its weight on the spread and skew. The boosted trees output the same three
parameters from the descriptors and eight summary statistics of the simulated maxima; $\tau$ is
re-estimated every 25 rounds, and early stopping and all scores use the exact integral.

\run{Selection and global refit.} The number of epochs or rounds is the median of the best values on
three inner folds; the model is then refitted on all training gauges of the fold. The choice among
the four candidates (network, network with a spread head, trees, and the average of the better
network and the trees) uses the inner-fold error over $Q_2$--$Q_{100}$, the score that tunes every
competing method. Inner folds chose the average in 12 of 15 outer folds and a network alone in
three; the trees alone were the weakest candidate (0.278 at $Q_{100}$ on basin folds). The global
model is refitted once to all 19,434 evaluation gauges with the choices made most often (27 epochs
for the network, 95 rounds for the trees), never from held-out scores. RiverLP3's held-out skews
lie between $-0.95$ and 0.60 (1st and 99th percentiles).

\run{Numerics.} Likelihood computations are in double precision. The Pearson type III log density
uses series expansions near $\kappa = 0$, so it passes smoothly into the Normal limit. The offset
integral (Equation~4) is found around its mode (32 safeguarded Newton steps) with 61
Gauss--Legendre nodes on each side, mapped to cluster near the mode, up to where the log integrand
has fallen by 50 or the support ends; mode and range carry no gradient. The trees use the Laplace
approximation with one differentiated Newton step. Predictive quantiles come from composite
Gauss--Legendre rules on $b/\tau$ over $[-12, 12]$ and bisection to $10^{-7}$. The LP3-likelihood
update uses a grid of the offset with step 0.01, truncated where a local year lies beyond the
curve's bound.

\run{Ablations.} The ablations (Table~\ref{tab:ablations}) use an earlier, fixed-settings network
(basin-fold error at $Q_{100}$ 0.269, against 0.244 for RiverLP3), changing one component at a time.
Without the offset no model was produced in any of the 15 folds: 32 of the 45 inner-fold fits
reached no finite validation likelihood. Penalties on $\kappa$ and $\tau$, weight decay and learned
descriptor gates made no measurable difference. LP3 is kept, as the distribution of United States
practice \citep{england2018bulletin17c}; without the offset, GEV and lognormal trained where LP3
did not, so a GEV likelihood with an offset remains untested.

\begin{table}
\caption{Ablations of the fixed-settings neural network (an earlier configuration of the neural network, not the selected RiverLP3 of Table 2; Text~\ref{txt:model}), changing one component at a time. Region-balanced mean absolute error of $\log_{10} Q_{100}$, in specific discharge (\sdunit) (difference from the fixed-settings neural network in brackets) and of $\log_{10} Q_{10}$ on basin folds.}
\label{tab:ablations}
\centering
\scriptsize
\begin{tabular}{lrrrr}
\toprule
Variant & Basin $Q_{100}$ & Landscape $Q_{100}$ & Climate $Q_{100}$ & Basin $Q_{10}$ \\
\midrule
Fixed-settings neural network & 0.269 & 0.296 & 0.362 & 0.240 \\
Simulation summarized by moments & 0.253 (-0.016) & 0.312 (+0.016) & 0.373 (+0.010) & 0.225 \\
No simulation inputs (descriptors only) & 0.264 (-0.005) & 0.343 (+0.047) & 0.384 (+0.022) & 0.230 \\
Simulation only (no descriptors) & 0.316 (+0.047) & 0.332 (+0.036) & 0.344 (-0.019) & 0.299 \\
Local-catchment averages & 0.284 (+0.015) & 0.305 (+0.008) & 0.384 (+0.022) & 0.257 \\
Upstream averages, no reach attributes & 0.267 (-0.002) & 0.304 (+0.008) & 0.363 (+0.001) & 0.238 \\
Local and upstream averages & 0.267 (-0.002) & 0.310 (+0.014) & 0.391 (+0.029) & 0.239 \\
Compact descriptor set (11) & 0.278 (+0.010) & 0.305 (+0.009) & 0.373 (+0.010) & 0.254 \\
No simulation term in $\mu$ & 0.245 (-0.023) & 0.291 (-0.005) & 0.321 (-0.041) & 0.217 \\
No penalties & 0.268 (-0.001) & 0.299 (+0.003) & 0.366 (+0.004) & 0.238 \\
Skew penalty only & 0.268 (-0.001) & 0.299 (+0.003) & 0.360 (-0.002) & 0.238 \\
Offset-spread penalty only & 0.268 (-0.001) & 0.299 (+0.003) & 0.366 (+0.004) & 0.238 \\
Weight decay only & 0.268 (-0.001) & 0.299 (+0.003) & 0.366 (+0.004) & 0.238 \\
Feature gates fixed open & 0.269 (+0.000) & 0.296 (+0.000) & 0.359 (-0.003) & 0.240 \\
Gate sparsity penalty only & 0.269 (+0.000) & 0.296 (+0.000) & 0.362 (+0.000) & 0.240 \\
All penalties & 0.268 (-0.001) & 0.299 (+0.003) & 0.360 (-0.002) & 0.238 \\
Equal gauge weights & 0.267 (-0.001) & 0.297 (+0.001) & 0.362 (-0.000) & 0.239 \\
Smaller neural network & 0.266 (-0.003) & 0.292 (-0.004) & 0.348 (-0.014) & 0.237 \\
Batch size 2048 & 0.267 (-0.001) & 0.302 (+0.006) & 0.361 (-0.001) & 0.238 \\
\midrule
\multicolumn{5}{l}{\textit{Value of the simulated flows, like for like: no simulation inputs minus no simulation term (paired)}}\\
Difference & +0.019 & +0.052 & +0.063 & +0.013 \\
95\% interval & [+0.012, +0.025] & [+0.042, +0.061] & [+0.048, +0.080] & [+0.007, +0.019] \\
\bottomrule
\end{tabular}
\par\vspace{2pt}\raggedright\fontsize{7}{8.5}\selectfont The fixed-settings neural network uses the 271 default descriptors: 266 averages over the full upstream area and five attributes of the reach itself (contributing area, distance to the outlet, longest channel path in the local catchment, total upstream channel length, mean channel slope). Local-catchment averages: 268 averages over the local catchment alone plus the five reach attributes (273). Local and upstream averages: both sets plus the reach attributes (539). Upstream averages without reach attributes: the 266 upstream averages alone, so this row tests removing the five reach attributes. Compact set: contributing area, channel slope, mean annual temperature, annual precipitation, precipitation seasonality, snow cover days, ruggedness, wetness index, topsoil clay and sand, shrub cover (upstream averages). Upstream area is used in every variant to express discharge per unit area. No simulation inputs: the simulated maxima are removed from the inputs, which also removes the simulation term of $\mu$; the last two rows compare it with the variant without that term on the same gauges (95\% interval from 1,000 basin bootstrap draws). The variant without the gauge offset produced no model (Text~\ref{txt:model}).
\end{table}

\stext{txt:protocols}{Held-out protocols and competing methods}

\run{Protocols.} Landscape folds group gauges into 20 regions clustered from descriptors alone;
climate folds merge them into five climate types by temperature, precipitation, evaporative demand
and snow cover. A space-time protocol (landscape folds, training on 1940--1989, scoring on
1995--2024) gave the same ranking: XGBoost 0.302 at $Q_{100}$, RiverLP3 0.309.

\run{Development cross-validation.} The folds were also used to compare model variants during
development, so all held-out scores are development cross-validation. The inner-fold choice among
the final candidates was within 0.001 in $\log_{10} Q_{100}$ of the best in hindsight.

\run{Intervals.} In each of 1,000 bootstrap draws every river basin of every fold receives a
Poisson(1) weight. Models, spreads and at-site curves are held fixed.

\run{Competing methods.} They use the same descriptors and simulated maxima (as mean, standard
deviation and skew where a method cannot read a series), learn from LP3 fits with $|\kappa| \le 1$
to the training records, and are tuned on inner folds: LP3, GEV and Gumbel curves fitted to the
reach's simulation and the official GEOGLOWS return periods; ridge, weighted ridge and spline
regression of quantiles; regression of LP3 or GEV parameters; region of influence; fixed clusters
with an index flood and L-moment growth curve; random forest and XGBoost regression of quantiles;
XGBoost quantile regression of annual maxima; and the record likelihood with a global offset, a
linear or an additive predictor.

\run{Updating test.} At the 17,242 held-out gauges per protocol with at least 30 positive years, the
first $k = 2$, 5, 10, 15 or 20 positive annual maxima update the curve; the updated curve is scored
against the full-record at-site curve, which favours a fit to the local years alone, and on at
least 10 later annual maxima seen by no method. XGBoost enters as an LP3 fitted to its quantiles.

\stext{txt:agreement}{Accuracy and calibration}

\run{Reference curves.} Resampling the years of each record 200 times gives a median bootstrap
standard deviation of the at-site $\log_{10} Q_T$ from 0.03 at $Q_2$ to 0.07 at $Q_{100}$ and 0.11
at $Q_{500}$. Noise of this size raises an MAE of 0.24 by about 0.01 and a difference between two
methods by less than 0.001. Scoring against LP3 curves with $|\kappa| \le 1.5$ or GEV curves moved
both methods' errors by less than 0.01 without changing the ranking.

\begin{figure}[t]
\centering
\includegraphics[width=\textwidth]{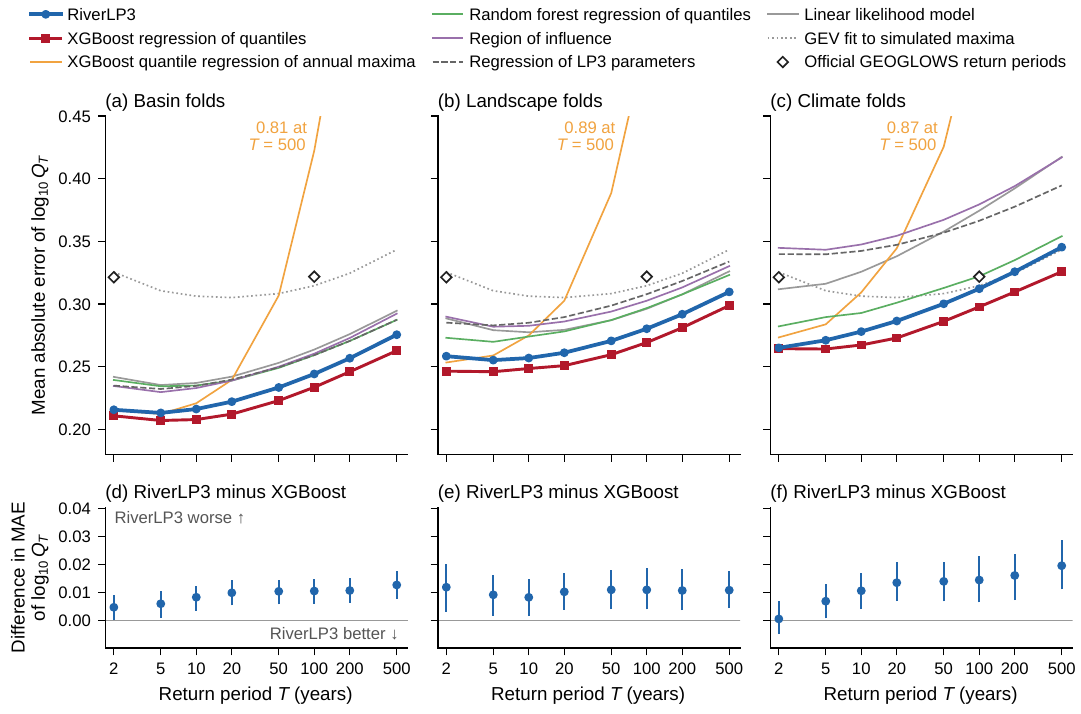}
\caption{Agreement with at-site curves at held-out gauges. (a)--(c) Region-balanced MAE of
$\log_{10} Q_T$ (specific discharge, \sdunit) against at-site LP3 curves (19,434 gauges per
protocol) for RiverLP3 (thick line, circles) and other methods, including XGBoost regression of
at-site quantiles (squares); official GEOGLOWS return periods (diamonds) exist at $T = 2$ and 100.
(d)--(f) RiverLP3 minus XGBoost (positive: RiverLP3 agrees less closely). Bars: 95\% basin cluster
bootstrap intervals.}
\label{fig:accuracy}
\end{figure}

\run{Accuracy.} Figure~\ref{fig:accuracy} shows the errors by return period. XGBoost's lead at
$Q_{100}$ had intervals 0.006 to 0.015, 0.004 to 0.019 and 0.007 to 0.023. RiverLP3 beat every other
learned method on basin folds by at least 0.013 at $Q_{100}$. Within a factor of 2 of the at-site
$Q_{100}$ were 71, 64 and 58\% of RiverLP3's 100-year floods and 74, 67 and 62\% of XGBoost's.
XGBoost's curve decreased between $Q_2$ and $Q_{500}$ at 49, 55 and 40\% of held-out gauges; no
RiverLP3 curve did. Trained on fitted at-site LP3 parameters instead of records, the same network
changed its error by less than 0.01: what training on records adds is the between-river variance,
the predictive curve and the update.

\run{Calibration.} Median curves are exceeded too often because of spread, not bias: the mean
$\log_{10}$ annual maximum lay above the predicted $\mu$ by only 0.012 to 0.026, against an offset
spread of 0.28 to 0.34. The departures were negatively skewed (skewness $-0.64$ to $-0.84$), so a
Normal offset is an approximation. Rivers also depart from their predicted spread and skew beyond
sampling noise, which is why one location spread cannot calibrate every return period. The spread
learned in training was too small partly because averaging the parameters of the ensemble members
drops their disagreement. At 0.9 to 6.4\% of held-out gauges an annual maximum lay above the upper
bound of the median curve; the predictive curve has none.

\stext{txt:spread}{The deployed offset spread}

\run{Estimator.} For the inner validation gauges of the five basin outer folds (44,281 inner
departures from gauges with at least 30 positive years), with $r$ the mean $\log_{10}$ annual
maximum minus the inner out-of-fold $\mu$ and $\sigma^2/n$ its sampling variance,
$e = (r - \bar r)^2 - \sigma^2/n$ has expectation $\tau^2(\mathbf{x})$ (Proposition~3). Every rule
is fitted to $e$ by least squares on these departures only; with no covariate it gives the nested
spread ($\tau = 0.298$).

\run{Dissimilarity index.} The model descriptors are standardized and projected on the 49 principal
components that hold 95\% of their variance among gauges. The dissimilarity index (DI) of a reach is
its distance to the nearest training gauge divided by the mean distance between training gauges
\citep{meyer2021aoa}; for inner gauges it is measured to the inner training gauges. The area of
applicability is $\mathrm{DI} \le 0.57$, the upper whisker of the DI of held-out gauges in basin
folds.

\run{Rules.} $\tau_{\mathrm{DI}}^2 = a + b\,\min(\mathrm{DI}, 0.77)$ (cap: 99th percentile of the
inner DI) gave $a = 0.0429$ and $b = 0.1441$. $\tau_{\mathrm{L}}$ is the spread head of the network
variant with a covariate-dependent spread (geometric mean over five seeds), from the inner models at
inner gauges, the outer refits at held-out gauges and the refit on all gauges on the river network.
The deployed rule keeps $a$ and $b$ and fits only $c = 1.010$, so that $c\,\tau_{\mathrm{L}}$ acts as
a floor where the network sees more spread than dissimilarity implies.

\run{Choice.} Table~\ref{tab:spreadrules} compares seven rules at held-out gauges. Three kept the
predictive $Q_{100}$ at or below 1\% in every protocol. $\tau_{\mathrm{DI}}$ alone left dry
catchments at 4.3 to 11.1\% with 53 to 69\% band coverage, and $\max(0.298, c\,\tau_{\mathrm{L}})$
left reaches outside the area of applicability at 1.07 to 1.34\% and widened dry catchments about
fivefold. The deployed rule was the only one at or below the nominal rate both overall and outside
the area of applicability, while bringing dry catchments from 5 to 11\% down to 2 to 5\%. The
jointly fitted version of the same form left landscape folds at 1.19\%.

\run{Deployment.} On the river network $\tau_{\mathrm{L}}$ is limited to its range at the 19,434
training gauges ($\le 1.211$; 99th percentile 0.55), so $\tau \le 1.223$ and the 90\% band is at
most a factor of about 100 either side of the median curve. The limit binds on 6.6\% of reaches
(41\% of reaches drier than 250~mm per year); in the held-out tests, with each outer training set's
own limit, it changed 11 of 58,302 predictions and left the exceedance of the predictive $Q_{100}$
at 0.540, 0.818 and 0.655\%. The 276,062 reaches (4.1\%) drier than the driest training gauge
(37.5~mm per year) are flagged \texttt{beyond\_gauge\_climate}. Source: RiverLP3 global product, this study.

\run{Caveats.} The parameters were fitted on inner-fold departures only, but the family of rules was
considered after the failure of one spread in dry catchments had been seen, and the choice among
rules used held-out gauges, so the choice, unlike the parameters, is not nested. The spread head
comes from a variant that inner folds selected as the neural member in 5 of 15 outer folds.

\begin{table}
\caption{Offset-spread rules at held-out gauges (17,242 per protocol with at least 30 positive
years; values for basin/landscape/climate folds). All parameters fitted on inner-fold departures
pooled over the basin folds (Text~\ref{txt:spread}). Exc.: share of years above the predictive
$Q_{100}$ of specific discharge (\%, nominal 1); arid: catchments drier than 250~mm per year (45
gauges); outside AOA: dissimilarity index above 0.57; cov.: share of gauges whose at-site $Q_{100}$
lies in the 90\% band (\%); risk: share of gauges with at least 50 years at which the
risk-targeted flood for 10\% in 50 years was exceeded (\%); size: median predictive $Q_{100}$
relative to one spread of 0.298.}
\label{tab:spreadrules}
\centering
\scriptsize
\setlength{\tabcolsep}{2pt}
\resizebox{\textwidth}{!}{%
\begin{tabular}{lllllllll}
\toprule
Rule & Exc. & Exc., arid & Exc., outside AOA & Cov. & Cov., arid & Risk & Size & Size, arid \\
\midrule
One spread ($\tau=0.298$) & 0.80/1.38/1.24 & 11.1/6.8/5.2 & 2.21/2.16/1.58 & 89/85/81 & 53/62/56 & 7.9/12.5/14.7 & 1.00/1.00/1.00 & 1.0/1.0/1.0 \\
$\tau_{\mathrm{DI}}$ only & 0.74/0.97/0.78 & 11.1/6.3/4.3 & 0.94/1.04/0.78 & 89/87/86 & 53/69/67 & 7.7/10.7/11.5 & 0.96/1.06/1.16 & 1.0/1.1/1.2 \\
$c\,\tau_{\mathrm{L}}$ only, no floor & 0.98/2.22/1.24 & 4.0/2.0/1.9 & 2.80/2.12/1.79 & 86/81/78 & 89/93/96 & 9.8/15.5/14.2 & 0.85/0.88/1.12 & 5.1/5.3/4.7 \\
$\max(0.298,\,c\,\tau_{\mathrm{L}})$ & 0.48/0.96/0.77 & 4.0/2.0/1.9 & 1.34/1.30/1.07 & 92/88/85 & 89/93/96 & 6.0/10.4/11.7 & 1.00/1.00/1.12 & 5.1/5.3/4.7 \\
$\max(\tau_{\mathrm{DI}},c\,\tau_{\mathrm{L}})$, joint fit & 0.74/1.19/0.86 & 4.8/2.7/2.2 & 1.03/1.12/0.88 & 88/86/84 & 87/93/96 & 8.5/12.4/12.6 & 0.86/0.95/1.13 & 3.7/3.8/3.4 \\
$\tau_{\mathrm{DI}}^2 + d\,\tau_{\mathrm{L}}^2$ & 0.72/1.21/0.68 & 5.1/2.8/2.2 & 0.88/0.89/0.76 & 88/87/86 & 87/93/98 & 8.6/12.0/10.9 & 0.87/0.99/1.22 & 3.2/3.6/3.4 \\
\textbf{Deployed}: $\max(\tau_{\mathrm{DI}},c\,\tau_{\mathrm{L}})$, two-step & 0.54/0.82/0.66 & 4.9/2.8/2.2 & 0.64/0.83/0.68 & 91/89/87 & 87/93/96 & 6.5/9.9/10.7 & 0.99/1.10/1.23 & 3.5/3.7/3.3 \\
\bottomrule
\end{tabular}}
\end{table}

\stext{txt:shape}{Lifetime-risk design and the shape-aware update}

\run{Computation and test.} The integral of Equation~7 uses the trapezoid rule on 321 points within
eight standard deviations of the offset; $Q^{*}$ is found by 45 bisection steps in $\log_{10} q$
(within 0.13 percentage points of the target on a 2,100-case grid). The observed risk is the
region-balanced share of held-out gauges with at least one of their first $L$ positive annual
maxima above the design ($L = 50$: 9,396 gauges per protocol; $L = 30$: 17,242). Each curve uses its
nested spread unless stated. At ungauged rivers RiverLP3's risk-targeted flood was exceeded at 0.79
to 1.14 times the target with $L = 30$ and 0.78 to 1.16 times with $L = 50$, for targets of 5 to
50\%; the model also predicted how far the return-period designs would miss, putting the median
curve's above and the predictive curve's below every target.

\run{The problem after updating.} After the first five local years updated the offset, the 10\%
design was exceeded at about twice the target with either update rule (Table~\ref{tab:riskshape}a,
``level only''). The posterior of the offset is narrow (median standard deviation 0.09), and both
rules treat the regional spread and skew as exact.

\run{Model.} The errors of the regional curve at a river,
$\mathbf{e} = (b,\ \ln\sigma_{\mathrm{true}} - \ln\sigma,\ \kappa_{\mathrm{true}} - \kappa)$, follow
$N(\mathbf{M}, \Sigma)$ with a full $3 \times 3$ covariance. For each outer fold, $\mathbf{M}$ and
$\Sigma$ are estimated on the inner validation gauges of that fold's training set by the simulated
method of moments: LP3 records simulated from the inner curves perturbed by $\mathbf{e}$, each with
its gauge's record length, must reproduce the mean and covariance of the at-site errors (record mean
minus $\mu$, log standard deviation minus $\ln\sigma$, sample skew minus $\kappa$). This removes the
sampling error and the bias of the sample skew by construction; no held-out gauge is used. Given the
$k$-year mean, the offset is updated conjugately at each of 37 Gauss--Hermite nodes over the
$(\ln\sigma, \kappa)$ errors, with node weights from the marginal density of the $k$-year mean, so
the local years also update the spread and skew; the lifetime risk is integrated over the nodes.

\run{Selection.} Variants (level only; floored posterior spread; an early-to-later change of level;
the shape model with zero-mean or fitted-mean (``centred'') errors; with and without the change of
level; each with both update rules) were compared on inner gauges ($L = 50$, $k = 5$) before the
held-out tables were compiled, by the mean absolute difference between observed and target risk
over six targets and three protocols. The centred shape model with the normal update was best
(1.24 percentage points, against 5.45 to 5.51 for level only). At $k = 0$ every shape variant was
too cautious on inner gauges, so the ungauged design keeps the offset alone.

\run{Held-out results.} With five local years the selected 10\% design was exceeded at 8.6, 9.6 and
8.6\% of gauges, against 16.7, 23.0 and 21.3\% for the level-only design, and over targets of 5 to
50\% at 0.66 to 1.15 times the target. With 2 to 20 years and $L = 30$ it was exceeded at 7.2 to
9.9\% (Table~\ref{tab:riskshape}b). Several other variants were also near or below the target; the
selection rule, fixed on inner gauges, decides among them.

\begin{table}
\caption{Risk-targeted design for a 10\% risk after the first $k$ positive annual maxima updated
the regional curve (Text~\ref{txt:shape}); values for basin/landscape/climate folds, RiverLP3 with
its nested spread. Observed: region-balanced share of held-out gauges (\%) with at least one of
the next $L$ annual maxima above the design. Size: median design relative to the level-only
design with the same update. (a) $k = 5$, $L = 50$ (7,008 gauges per protocol). (b) The selected
variant with the normal update, $L = 30$ (16,389, 15,183, 13,303 and 9,396 gauges for $k = 2$, 5,
10 and 20).}
\label{tab:riskshape}
\centering
\scriptsize
\begin{tabular}{llll}
\multicolumn{4}{l}{(a) Variants, $k = 5$, $L = 50$}\\
\toprule
Variant & Update & Observed (\%) & Size \\
\midrule
Level only & normal & 16.7/23.0/21.3 & 1.00/1.00/1.00 \\
Level only, floored posterior spread & normal & 11.0/12.5/13.5 & 1.18/1.27/1.28 \\
Level, plus early-to-later change & normal & 11.8/14.7/14.4 & 1.14/1.18/1.20 \\
Shape (zero-mean curve errors) & normal & 6.6/7.8/8.0 & 1.32/1.48/1.43 \\
Shape, plus change & normal & 4.9/5.4/6.0 & 1.44/1.63/1.58 \\
\textbf{Shape, centred (selected)} & normal & 8.6/9.6/8.6 & 1.22/1.37/1.41 \\
Shape, centred, plus change & normal & 6.2/6.6/6.5 & 1.34/1.51/1.57 \\
Level only & likelihood & 16.7/22.9/21.5 & 1.00/1.00/1.00 \\
Level only, floored posterior spread & likelihood & 10.8/11.9/12.3 & 1.19/1.29/1.31 \\
Level, plus early-to-later change & likelihood & 11.6/14.6/14.1 & 1.14/1.18/1.20 \\
Shape (zero-mean curve errors) & likelihood & 9.0/11.6/11.9 & 1.16/1.22/1.19 \\
Shape, plus change & likelihood & 6.8/7.6/8.5 & 1.28/1.39/1.35 \\
Shape, centred & likelihood & 10.8/12.5/11.7 & 1.10/1.21/1.20 \\
Shape, centred, plus change & likelihood & 8.1/8.1/8.5 & 1.22/1.37/1.37 \\
\bottomrule
\end{tabular}

\medskip
\begin{tabular}{lll}
\multicolumn{3}{l}{(b) Selected variant, normal update, $L = 30$}\\
\toprule
$k$ & Observed (\%) & Size \\
\midrule
2 & 9.0/9.8/8.3 & 1.12/1.25/1.25 \\
5 & 8.6/9.9/8.4 & 1.17/1.31/1.34 \\
10 & 7.8/9.3/7.9 & 1.20/1.34/1.38 \\
20 & 7.2/8.8/7.5 & 1.22/1.36/1.41 \\
\bottomrule
\end{tabular}
\end{table}

\stext{txt:inputs}{Input importance and area of applicability}

\begin{figure}[t]
\centering
\includegraphics[width=\textwidth]{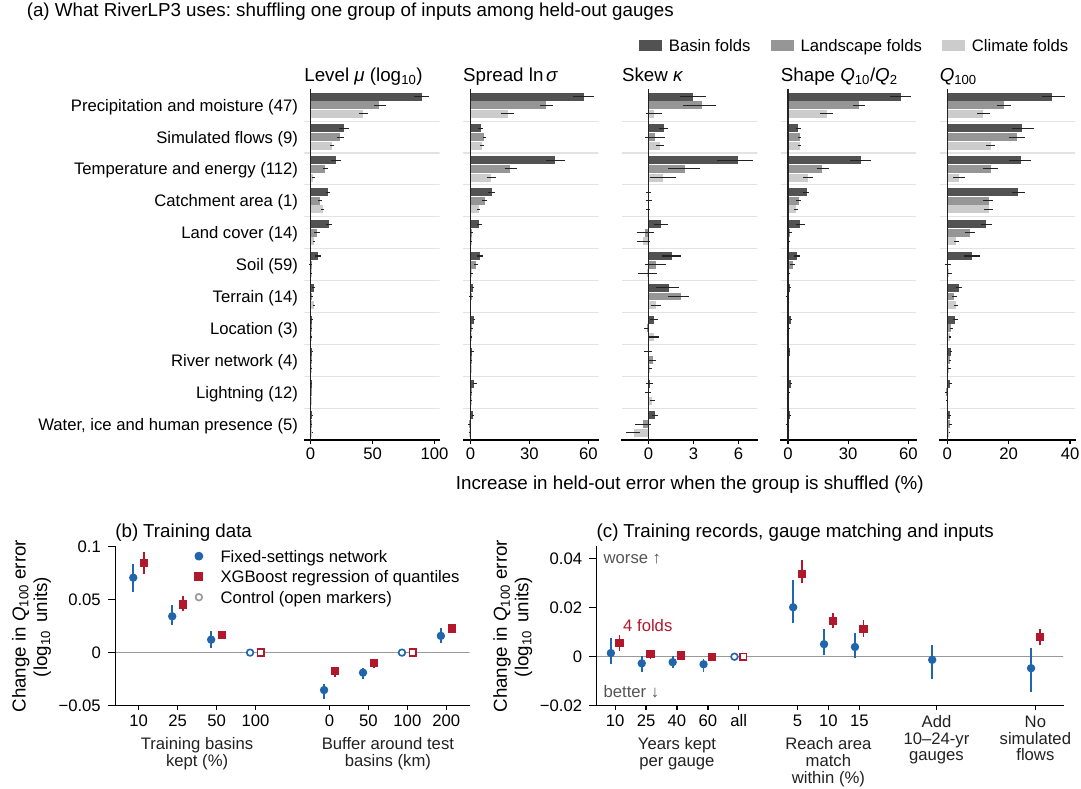}
\caption{(a) Percent increase in held-out MAE when one group of inputs is shuffled, for the model
selected in each fold, on basin, landscape and climate folds (dark to light grey), for $\mu$,
$\ln\sigma$, $\kappa$, the shape $\log_{10}(Q_{10}/Q_2)$ and $Q_{100}$ (specific discharge,
\sdunit). (b, c) Change in MAE of $Q_{100}$ on basin folds when one aspect of training changes,
relative to a control (positive is worse), for the fixed-settings network (circles) and XGBoost
(squares). Bars: 95\% basin bootstrap intervals.}
\label{fig:importance}
\end{figure}

\run{Permutation importance.} For the model selected in each outer fold, groups of inputs were
shuffled together at the fold's held-out gauges, ten times and without refitting
\citep{fisher2019all}; importance is the mean percent increase in MAE against the at-site
estimates of $\mu$, $\ln\sigma$, $\kappa$ and $Q_T$ (Figure~\ref{fig:importance}a). Precipitation
set the level on basin folds (89.5\% for $\mu$) and, with temperature, the spread (57.9 and 42.9\%);
no group raised the error of $\kappa$ by more than 5.9\%. At $Q_{100}$ precipitation (34.1\%),
simulated flows (24.4\%), temperature (24.0\%) and catchment area (23.2\%) mattered about equally on
basin folds, and the simulated flows led on landscape and climate folds. Importance shows what the
model relies on, not what causes floods.

\run{Sensitivity.} Retraining the fixed-settings network and XGBoost on basin folds with one change
at a time (Figure~\ref{fig:importance}b,c) showed that skill depends most on the distance to the
nearest training gauge: removing the 100~km buffer helped, and adding gauges with 10 to 24 years in
already gauged basins did not.

\begin{figure}[t]
\centering
\includegraphics[width=\textwidth]{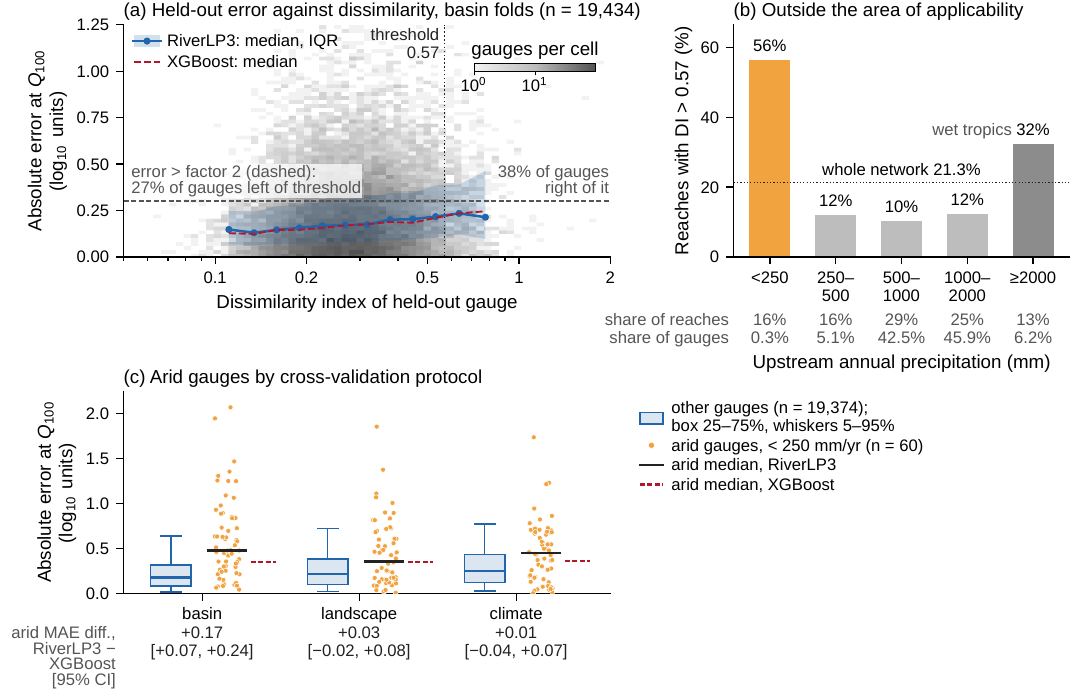}
\caption{Area of applicability. (a) Absolute error of held-out $\log_{10} Q_{100}$ (specific
discharge, \sdunit) against the dissimilarity index (DI) on basin folds; line and band: RiverLP3
median and interquartile range; dashed: XGBoost median; dotted: DI threshold 0.57. (b) Share of
river-network reaches above the threshold by upstream annual precipitation. (c) Error at the 60 arid
gauges (below 250~mm per year) and at other gauges.}
\label{fig:aoa}
\end{figure}

\run{Area of applicability.} Errors grew only weakly with the DI (rank correlations 0.10 to 0.15;
Figure~\ref{fig:aoa}a), so the flag marks extrapolation, not reliability. On the river network
21.2\% of reaches lie outside the area of applicability, including 56\% of reaches drier than
250~mm per year (Figure~\ref{fig:aoa}b). At the 60 evaluation gauges in dry catchments the
basin-fold error at $Q_{100}$ was 0.638, against 0.472 for XGBoost and 0.243 at other gauges
(Figure~\ref{fig:aoa}c), which is why the deployed spread widens there.

\stext{txt:proofs}{Propositions: statements, proofs and numerical checks}

Propositions~1 to 5 are parts (a) to (e) of the Proposition of the main text; Equations~S1 to S3
are stated here.

\begin{proposition}[Gaussian limit]
\label{prop:gls}
Let $\kappa = 0$, $\bar y_s$ be the mean of the $n_s$ values $y_{st}$ and
$S_s^2 = \sum_t (y_{st}-\bar y_s)^2$. Then
$\log p(\mathbf{y}_s) = \ell^{G}_s + \ell^{W}_s + c(n_s)$, where
\[
\ell^{G}_s = -\tfrac12 \log\!\left[2\pi\left(\tau^2 + \tfrac{\sigma_s^2}{n_s}\right)\right]
- \frac{(\bar y_s - \mu_s)^2}{2\left(\tau^2 + \sigma_s^2/n_s\right)},\qquad
\ell^{W}_s = -(n_s - 1)\log\sigma_s - \frac{S_s^2}{2\sigma_s^2},
\]
and $c(n_s)$ does not depend on the parameters. The term $\ell^G_s$ is the likelihood of a
regression of the at-site mean $\bar y_s$ on $\mu(\mathbf{x}_s)$ with error variance
$\tau^2 + \sigma_s^2/n_s$; with $\mu(\mathbf{x}) = \mathbf{x}^{\top}\boldsymbol\beta$ and unit
weights it is the GLS model of \citet{stedinger1985regional} for independent sites, with
model-error variance $\tau^2$ and the sampling variance $\sigma_s^2/n_s$ taken from the model
instead of being plugged in. The term $\ell^W_s$ is the $\chi^2_{n_s-1}$ likelihood of the
within-site variation and does not involve $\mu$ or $\tau$. Under the weights of
Equation~5 of the main text, river $s$ enters the regression with weight
$\sqrt{n_s}/(n_s\tau^2 + \sigma_s^2)$, against $1/(\tau^2 + \sigma_s^2/n_s)$ in GLS.
\end{proposition}

\begin{proposition}[Predictive curve]
\label{prop:predictive}
The predictive distribution of $y$ has mean $\mu$, variance $\sigma^2 + \tau^2$ and skew
$\tilde\kappa = \kappa\,(1 + \tau^2/\sigma^2)^{-3/2}$, and a positive density on the whole
real line, so it has no upper bound. For $\kappa = 0$,
$\log_{10}\tilde Q_T = \mu + (\sigma^2+\tau^2)^{1/2} z_T$, with $z_T$ the standard Normal
quantile of probability $1 - 1/T$, and
\begin{equation}
\log_{10}\bigl(\tilde Q_T / Q_T\bigr) = z_T\left[(\sigma^2+\tau^2)^{1/2} - \sigma\right],
\tag{S1}\label{eq:worth}
\end{equation}
which is positive exactly when $T > 2$.
\end{proposition}

\begin{proposition}[Out-of-fold spread]
\label{prop:oof}
Let $\hat\mu_{-s}$ be fitted without river $s$ and independently of it, and
$d_s = \bar y_s - \hat\mu_{-s}(\mathbf{x}_s)$. Then
\begin{equation}
\E\bigl[d_s^2\bigr] = \tau^2 + \frac{\sigma_s^2}{n_s}
+ \E\bigl[(\mu(\mathbf{x}_s) - \hat\mu_{-s}(\mathbf{x}_s))^2\bigr],
\tag{S2}\label{eq:oof}
\end{equation}
so the moment estimator $\hat\tau^2 = \overline{d_s^2} - \overline{\sigma_s^2/n_s}$ is
unbiased for $\tau^2_{\mathrm{eff}} = \tau^2 + \mathrm{MSE}_{\mathrm{oof}}$, the variance of
a new river's location about the fitted mean, where $\mathrm{MSE}_{\mathrm{oof}}$ is the
out-of-fold mean squared error of the fitted mean, the average of the last term over rivers. For the in-sample residual
$r_s = \bar y_s - \hat\mu(\mathbf{x}_s)$ of a fit that used river $s$,
\begin{equation}
\E\bigl[r_s^2\bigr] = \tau^2 + \frac{\sigma_s^2}{n_s}
+ \E\bigl[(\mu(\mathbf{x}_s) - \hat\mu(\mathbf{x}_s))^2\bigr]
- 2\Cov\bigl[\bar y_s, \hat\mu(\mathbf{x}_s)\bigr].
\tag{S3}\label{eq:insample}
\end{equation}
\end{proposition}

\begin{proposition}[Updating]
\label{prop:update}
Let $y_1, \dots, y_k$ be local years of a river with known $(\mu, \sigma, \kappa)$ and prior
$b \sim N(0, \tau^2)$. (a) For any $\kappa$, the normal update $w(\bar y_k - \mu)$ is the
best linear unbiased predictor of $b$, with mean squared error $(1-w)\tau^2$. (b) For
$\kappa = 0$ the posterior of $b$ is exactly $N\bigl(w(\bar y_k - \mu), (1-w)\tau^2\bigr)$.
(c) For $|\kappa| \le 2$ the LP3-likelihood posterior is log-concave, so it has a single
mode, and it is truncated to the offsets that keep every local year inside the support:
$b \ge \max_t y_t - \mu - 2\sigma/|\kappa|$ for $\kappa < 0$, and
$b \le \min_t y_t - \mu + 2\sigma/\kappa$ for $\kappa > 0$.
\end{proposition}

\begin{proposition}[Lifetime risk]
\label{prop:risk}
Let $F$ be the distribution function of the largest of $L$ annual values of $y$ on the
median curve, $m$ its mode, and $Q_{T_R}$ and $\tilde Q_{T_R}$ the $T_R$-year floods of the
median and predictive curves. (a) $Q^{*} \le \tilde Q_{T_R}$. (b) If $|\kappa| \le 2$ and
$R \le [1 - F(m)]/2$, then $Q^{*} \ge Q_{T_R}$. (c) As $\tau \to 0$, $Q^* \to Q_{T_R}$. For
$\kappa < 0$ and $L \to \infty$,
\[
\log_{10} Q^{*} \to \mu + 2\sigma/|\kappa| + \tau\,\Phi^{-1}(1-R),
\]
while $\log_{10} Q_{T_R} \to \mu + 2\sigma/|\kappa|$, the upper bound of the median curve.
\end{proposition}

Throughout, $\varepsilon$ is a standardized Pearson type III variable (mean 0, variance 1,
skew $\kappa$), $b \sim N(0,\tau^2)$ is independent of the years of the river, and $\log$ in
$\log q$ is $\log_{10}$.

\begin{proof}[Proof of Proposition~1]
At $\kappa = 0$, $\mathbf{y}_s \mid b \sim N\bigl((\mu_s + b)\mathbf{1}, \sigma_s^2 I\bigr)$,
so after integrating out $b$, $\mathbf{y}_s \sim N(\mu_s\mathbf{1}, \Sigma_s)$ with
$\Sigma_s = \sigma_s^2 I + \tau^2 \mathbf{1}\mathbf{1}^{\top}$. The vector $\mathbf{1}$ is an
eigenvector of $\Sigma_s$ with eigenvalue $\sigma_s^2 + n_s\tau^2$, and its orthogonal
complement has eigenvalue $\sigma_s^2$ with multiplicity $n_s - 1$. Hence
$\det\Sigma_s = \sigma_s^{2(n_s-1)}(\sigma_s^2 + n_s\tau^2)$ and
$(\mathbf{y}_s - \mu_s\mathbf{1})^{\top}\Sigma_s^{-1}(\mathbf{y}_s - \mu_s\mathbf{1}) =
S_s^2/\sigma_s^2 + n_s(\bar y_s - \mu_s)^2/(\sigma_s^2 + n_s\tau^2)$. Inserting both into
the Normal log density and writing $\sigma_s^2 + n_s\tau^2 = n_s(\tau^2 + \sigma_s^2/n_s)$
gives the stated decomposition with
$c(n) = -\tfrac{n-1}{2}\log 2\pi - \tfrac12\log n$. The term $\ell^G_s$ is the log density
of $\bar y_s \sim N(\mu_s, \tau^2 + \sigma_s^2/n_s)$, and $\ell^W_s$ is, up to a constant,
the log density of $S_s^2 \sim \sigma_s^2\chi^2_{n_s-1}$. With
$\mu(\mathbf{x}) = \mathbf{x}^{\top}\boldsymbol\beta$ and unit weights, $\sum_s \ell^G_s$ is
the Gaussian likelihood of $\bar{\mathbf{y}} = X\boldsymbol\beta + \boldsymbol\delta +
\boldsymbol\eta$, with model error $\boldsymbol\delta \sim N(\mathbf{0}, \tau^2 I)$ and
sampling error $\boldsymbol\eta$ of diagonal covariance
$\operatorname{diag}(\sigma_s^2/n_s)$: the GLS model of \citet{stedinger1985regional} for
the at-site mean with independent sites. Under the weights $n_s^{-1/2}$ the contribution
of river $s$ to the regression criterion is
$n_s^{-1/2}(\bar y_s - \mu_s)^2/(\tau^2 + \sigma_s^2/n_s) =
\sqrt{n_s}\,(\bar y_s - \mu_s)^2/(n_s\tau^2 + \sigma_s^2)$.
\end{proof}

\begin{proof}[Proof of Proposition~2]
The predictive variable is $y = \mu + b + \sigma\varepsilon$ with $b$ and $\varepsilon$
independent, so its cumulants are sums: mean $\mu$, variance $\tau^2 + \sigma^2$, and third
cumulant $0 + \sigma^3\kappa$, because the third cumulant of a Normal variable is zero. The
skew is $\sigma^3\kappa/(\sigma^2+\tau^2)^{3/2} = \kappa(1 + \tau^2/\sigma^2)^{-3/2}$. The
density of $y$ is $\int \sigma^{-1} g\bigl((y - \mu - b)/\sigma\bigr)\phi(b; 0, \tau)\,db$.
For every $y$ the integrand is positive on the half-line of $b$ for which
$(y - \mu - b)/\sigma$ lies in the support of $g$, so the density is positive everywhere and
the distribution is unbounded. At $\kappa = 0$, $y \sim N(\mu, \sigma^2 + \tau^2)$, which
gives $\tilde Q_T$ and, with $\log_{10} Q_T = \mu + \sigma z_T$,
Equation~S1. For $\tau > 0$ the bracket in Equation~S1 is positive,
and $z_T > 0$ exactly when $1 - 1/T > 1/2$, that is, $T > 2$.
\end{proof}

\begin{proof}[Proof of Proposition~3]
Write $\bar y_s = \mu_s + b_s + \sigma_s\bar\varepsilon_s$, where $\bar\varepsilon_s$ is the
mean of $n_s$ independent standardized variables, so $\E\bar\varepsilon_s = 0$ and
$\Var(\sigma_s\bar\varepsilon_s) = \sigma_s^2/n_s$. Then
$d_s = b_s + \sigma_s\bar\varepsilon_s + e_s$ with
$e_s = \mu_s - \hat\mu_{-s}(\mathbf{x}_s)$. The offset and the year effects are independent
with mean zero, and $\hat\mu_{-s}$ is independent of both, so every cross product has zero
expectation (for example $\E[b_s e_s] = \E[b_s]\E[e_s] = 0$), which gives
Equation~S2. Averaging over rivers,
$\E[\overline{d_s^2}] - \overline{\sigma_s^2/n_s} = \tau^2 + \mathrm{MSE}_{\mathrm{oof}}$.
Using the variance of $d_s$ instead of its mean square subtracts the squared mean departure,
a bias shared by all rivers. For the in-sample residual,
$r_s = (\bar y_s - \mu_s) - (\hat\mu_s - \mu_s)$ with
$\E[(\bar y_s - \mu_s)^2] = \tau^2 + \sigma_s^2/n_s$ and, because $\E[\bar y_s - \mu_s] = 0$
and $\mu_s$ is fixed,
$\E[(\bar y_s - \mu_s)(\hat\mu_s - \mu_s)] = \Cov(\bar y_s, \hat\mu_s)$. Expanding the square
gives Equation~S3. The covariance is the covariance penalty of
\citet{efron2004estimation}: if $\hat\mu$ reproduced every training mean, all $r_s$ would
vanish and a spread fitted to them would be zero, whatever $\tau$.
\end{proof}

\begin{proof}[Proof of Proposition~4]
(a) Let $u_t = y_t - \mu = b + \sigma\varepsilon_t$. Then
$\Cov(b, \mathbf{u}) = \tau^2\mathbf{1}$ and
$\Var(\mathbf{u}) = \sigma^2 I + \tau^2\mathbf{1}\mathbf{1}^{\top}$ for any $\kappa$, since the
distribution of $\varepsilon_t$ enters only through its mean 0 and variance 1. The linear
predictor $\mathbf{c}^{\top}\mathbf{u}$ that minimizes $\E(b - \mathbf{c}^{\top}\mathbf{u})^2$
solves $\Var(\mathbf{u})\,\mathbf{c} = \tau^2\mathbf{1}$; as $\mathbf{1}$ is an eigenvector
with eigenvalue $\sigma^2 + k\tau^2$, $\mathbf{c} = \tau^2\mathbf{1}/(\sigma^2 + k\tau^2)$ and
$\mathbf{c}^{\top}\mathbf{u} = w(\bar y_k - \mu)$. It is unbiased, because
$\E[\mathbf{c}^{\top}\mathbf{u}] = 0 = \E[b]$, and its mean squared error is
$\tau^2 - \mathbf{c}^{\top}\Cov(b,\mathbf{u}) = \tau^2 - w\tau^2$. (b) At $\kappa = 0$,
$(b, \mathbf{u})$ is jointly Normal, so the posterior is Normal with the best linear
predictor as its mean and its mean squared error as its variance. (c) For
$0 < |\kappa| \le 2$, $\varepsilon$ is an affine function of a gamma variable with shape
$4/\kappa^2 \ge 1$, whose log density $(4/\kappa^2 - 1)\log x - x$ is concave on its
support; for $\kappa = 0$, $g$ is Normal. Each factor
$g\bigl((y_t - \mu - b)/\sigma\bigr)$ is therefore log-concave in $b$, as is
$\phi(b; 0, \tau)$, and a product of log-concave functions is log-concave; the strictly
concave Normal factor makes the mode unique. The factor of year $t$ is positive only where
$(y_t - \mu - b)/\sigma$ lies in the support of $\varepsilon$, which is
$(-\infty, 2/|\kappa|)$ for $\kappa < 0$ and $(-2/\kappa, \infty)$ for $\kappa > 0$;
intersecting over $t$ gives the stated half-lines.
\end{proof}

\begin{proof}[Proof of Proposition~5]
Let $M_0$ be the largest of $L$ annual values on the median curve, with distribution
function $F$. Given $b$, the $L$ values are those of the median curve shifted by $b$, so their
largest is $M_0 + b$ with $M_0$ independent of $b$, and
$R_L(q) = 1 - \E_b[F(\log q - b)]$, continuous and decreasing in $q$.

(a) The map $p \mapsto (1-p)^L$ is convex, so by Jensen's inequality
$\E_b[(1-p_b)^L] \ge (1 - \E_b p_b)^L$, that is, $R_L(q) \le 1 - [1 - R_1(q)]^L$. At
$q = \tilde Q_{T_R}$, $R_1 = 1/T_R$ (Equation~6), so
$R_L(\tilde Q_{T_R}) \le 1 - (1 - 1/T_R)^L = R$, and since $R_L$ decreases,
$Q^* \le \tilde Q_{T_R}$.

(b) Let $c = \log Q_{T_R}$, so $F(c) = (1-1/T_R)^L = 1 - R$. It suffices to show
$\E_b[F(c - b)] \le F(c)$, i.e. $R_L(Q_{T_R}) \ge R$. As $b$ is symmetric,
$\E_b[F(c-b)] = \E_b\bigl[\{F(c - |b|) + F(c + |b|)\}/2\bigr]$, so it suffices that
$F(c+u) - F(c) \le F(c) - F(c-u)$ for all $u \ge 0$. For $|\kappa| \le 2$ the annual density
$g$ is log-concave (proof of Proposition~4), hence so is its distribution
function $G$, and the density of $M_0$, $L\,G^{L-1}g$, is log-concave and thus unimodal with
mode $m$. The condition on $R$ gives $1 - F(c) < 1 - F(m)$, so $c > m$. If $u \le c - m$,
the density of $M_0$ is non-increasing on $[c-u, c+u]$, so the mass of $[c, c+u]$ is at most
that of $[c-u, c]$. If $u > c - m$, then
$F(c) - F(c-u) \ge F(c) - F(m) = 1 - R - F(m) \ge R = 1 - F(c) \ge F(c+u) - F(c)$. Hence
$Q^* \ge Q_{T_R}$. If $F$ is Gumbel, $F(m) = e^{-1}$ and the bound on $R$ is
$(1 - e^{-1})/2 \approx 0.32$. For $\kappa < 0$ the largest value of a variable bounded
above, with density $\propto (B - y)^{\alpha-1}$ near its bound $B$, approaches a reversed
Weibull law with shape $\alpha = 4/\kappa^2$, for which $F(m) = \exp(-1 + 1/\alpha)$ when
$\alpha > 1$, so the bound is smaller.

(c) As $\tau \to 0$, $b \to 0$ in probability and $R_L(q) \to 1 - F(\log q)$, whose
solution of $R_L = R$ is $Q_{T_R}$. For $\kappa < 0$ the annual values are bounded above by
$B = \mu + 2\sigma/|\kappa|$ with positive density just below $B$, so $M_0 \to B$ in
probability as $L \to \infty$, and $F(c) = 1 - R$ forces $c \to B$. Then $M_0 + b \to B + b$
in distribution and $R_L(q) \to 1 - \Phi\bigl((\log q - B)/\tau\bigr)$; this limit is
continuous and strictly decreasing, so the solution of $R_L = R$ converges to
$B + \tau\,\Phi^{-1}(1-R)$.
\end{proof}

\run{Numerical checks.} The quadrature reproduces the predictive mean, variance and skew of
Proposition~2 to within $10^{-7}$, and the closed form at $\kappa = 0$ to $5\times10^{-12}$. For
Proposition~3, the learned $\tau^2$ was 0.048, 0.049 and 0.045 and the nested $\tau^2$ 0.089, 0.123
and 0.115, larger in all 15 outer folds; the variance of $\hat\mu$ between refits, a lower bound on
part of the out-of-fold error, covers only 16 to 25\% of the gap, so the data are consistent with
the proposition but cannot decompose the gap. For Proposition~4, RiverLP3's held-out skews lie
between $-1.34$ and 1.18, so its LP3-likelihood posterior is always log-concave; a revealed year lay
outside the support at $b = 0$ at 0.5 to 1.8\% of gauges for RiverLP3 and 8.9 to 13.5\% for the LP3
fitted to XGBoost's quantiles. For Proposition~5, on a grid of 2,100 parameter combinations bound
(a) held in every case and bound (b) in all 1,125 that meet its condition (threshold 0.16 to 0.31),
and neither failed where it applies in 60,000 held-out cases. The limit of part (c) is approached
slowly unless the skew is strongly negative.

\FloatBarrier

\FloatBarrier

\end{document}